\documentclass[12pt]{article}
\usepackage[utf8]{inputenc}
\usepackage{amsmath, amssymb, eucal}
\usepackage{authblk}
\usepackage{graphicx}
\usepackage{hyperref}
\usepackage{geometry}
\usepackage{subcaption}
\usepackage{parskip}
\usepackage[
  backend=biber,
  style=nature,
  doi=false,
  url=false,
  isbn=true,
  eprint=true,
]{biblatex}
\title{\textbf{Holographic Probes in Charged AdS Black Holes with String Cloud and Quintessence}}
\author{Indra K.P. Chettri\footnote{E-mail: indrapandey.smit@gmail.com and indra\_202410054@smit.smu.edu.in}, Rishi Pokhrel\footnote{E-mail: rishipokhrel.smit@gmail.com and  rishi\_20211037@smit.smu.edu.in}, Tanay K. Dey\footnote{E-mail: tanay.d@smit.smu.edu.in and tanay.dey@gmail.com}}
\affil{Department of Physics, Sikkim Manipal Institute of Technology, Sikkim Manipal University, Majitar, Rangpo, Pakyong District, Sikkim, 737136, India}
\date{}

\begin{document}

\maketitle

\begin{abstract}
We holographically study the effect of quintessence's presence in the bulk geometry on a baryon-rich, strongly coupled $\mathcal{N}=4$ Super Yang–Mills back reacted thermal plasma living in the boundary. Focusing on heavy probes, we analyze the heavy quark drag force, jet quenching parameter, the screening length and binding energy of a quark–antiquark pair. The finite baryon potential, temperature, rapidity parameter, density of quintessence and string cloud density enhance the drag force, jet quenching and binding energy, while reducing the screening length, indicating an earlier onset of the thermal plasma phase. The drag force is significant at higher velocity and temperature in presence of quintessence due to enhancement of medium's interactions. Similarly, jet quenching is significant at higher temperature in presence of quintessence. In addition to that, we compare the parallel and perpendicular orientations of quark-antiquarks pair for different magnitudes of quintessential density and baryon which demonstrates that quark–antiquark pairs oriented perpendicular to the direction of motion dissociate earlier than those aligned parallel.
\end{abstract}
\clearpage

\section{Introduction}
The Quark–Gluon Plasma (QGP) \cite{adams2005experimental} is a high-energy state of matter that is thought to emerge when heavy nuclei collide at extreme energies, such as those achieved in laboratory experiments at the Relativistic Heavy Ion Collider (RHIC) and the Large Hadron Collider (LHC). Several studies \cite{heinz2013collective, ryu2015importance} have investigated that QGP possesses the behavior of the perfect relativistic fluid and is strongly coupled when it interact with external energetic probe. Therefore, the strong coupling techniques are required to study QGP. The traditional field theory methods are often inadequate for analyzing this strongly coupled systems. However, AdS/CFT conjecture \cite{maldacena1998wilson} is utilised since its discovery to explore strongly coupled gauge theories. In the framework of the Anti-de Sitter/Conformal Field Theory (AdS/CFT) conjecture, a conformal field theory or more generally a gauge theory defined in physical spacetime with strong interactions can be equivalently described by a weakly coupled string theory living in an AdS background. This approach makes it possible to translate challenging problems involving the dynamics of quantum phases of matter under strong coupling into more tractable descriptions within string theory or supergravity. The number of research have been performed in the field of QGP through AdS/CFT \cite{dewolfe2014heavy, casalderrey2014gauge} past two decades. One of the most significant discoveries is the universality of the shear viscosity to entropy density ratio, $\eta/s \geq 1/4\pi$, which holds good across all quantum field theories, including QGP \cite{kovtun2005viscosity, policastro2001shear} and it turns out that the RHIC data is consistent with this lower bound \cite{witten1997conformal}.

Within the framework of AdS/CFT, a quark is modeled by the end points of a fundamental string which is connected to the boundary of an AdS black hole. The two ends of an open strings serves as carriers of fundamental charges associated with the $SU(N)$ gauge group, while the string stretches radially into the bulk connecting the boundary to the interior geometry. The quark mass scales with the string length, reflecting a direct proportionality between these two quantities. The meson is described by the string with both ends are connected with the boundary and body of the string hanging in the bulk.
The hydrodynamical properties of thermal plasma with flavour quarks are studied by introducing an external probe quark which corresponds to an external probe string in the dual gravity of thermal plasma with string cloud. The trailing string profile of the probe string holographically encodes the energy dissipated by the probe quark as it experiences a drag force while propagating through the plasma. The dynamics of a heavy quark traversing the thermal $\mathcal{N}=4$ SYM plasma, particularly the drag force acting upon it, have been widely explored in the literature \cite{herzog2006energy, gubser2006drag, chakrabortty2011dissipative, matsuo2006drag, nakano2007drag, caceres2006drag, talavera2007drag, Fadafan:2008gb}. The suppression of high transverse momentum heavy quarks as they propagate through the QGP at extreme temperatures are described by the jet quenching parameter \cite{liu2006calculating, gubser2006drag, liu2006calculating, chakrabortty2016back}. The methodology for determining the jet quenching parameter was developed in \cite{caceres2006drag, Chakrabortty:2016xcb} which has been utilized to study this phenomenon in many setups \cite{nakano2007drag, caceres2006drag, bertoldi2007holography}. The screening length or the maximum separation distance of $q\bar{q}$ pairs has been extensively studied in \cite{liu2007anti, liu2007anti, brandhuber1998wilson, rey1998wilson, maldacena1998wilson, natsuume2007screening, xu2015screening, chakrabortty2016back}. The other significant results are discussed in\cite{krishnan2008baryon,athanasiou2008velocity,sin2009holographic,atmaja2015holographic,sadeghi2010screening}. Baryonic effects and 't Hooft coupling corrections are considered separately in \cite{Pokhrel:2024wht} and \cite{Pokhrel:2025kxy} respectively. Their combined influence is subsequently explored in \cite{Pokhrel:2026dmp} by incorporating both contributions into a back-reacted thermal plasma to study the hydrodynamic behavior of the thermal QGP.

This work explores the transport behavior of a thermal plasma within the holographic framework, where the gravitational background is described by a charged AdS black hole modified by a string cloud and surrounded by quintessence. The quintessence represents the dynamic, time-evolving dark energy rather than a constant dark energy provided by cosmological constant in the spacetime. The dynamic dark energy generates the repulsive anti-gravitational force required to drive the currently observed accelerating expansion of the universe \cite{tsujikawa2013quintessence}. A slowly evolving scalar field rather than a strictly constant vacuum energy describe the dynamic dark energy\cite{ratra1988cosmological, wetterich1988cosmology, Copeland:2006wr, Tsujikawa:2010sc, Linder:2007wa}. Within the frame work of string theory, axions, ultra light scalar field arising from string compactification provide especially attractive candidates for quintessence \cite{Cicoli:2024yqh}. Axions naturally possess an approximate shift symmetry that protects their potential from large quantum corrections and helps to maintain the slow evolution required for cosmic acceleration. In the model considered in \cite{Panda:2010uq, Gupta:2011yj}, the quintessence field is identified with an axion whose shift symmetry is broken by brane effects in highly warped regions of the compactification. This mechanism generates a slowly varying potential that can drive the late-time acceleration of the universe while remaining compatible with moduli stabilization and supersymmetry-breaking effects. The resulting framework offers a string-theoretic realization of quintessence and predicts a dark energy equation of state that may evolve with time and potentially differ from that of a pure cosmological constant.

In \cite{kiselev2003quintessence}, Kiselev derived a new solution for the state parameter $\omega_q$ of quintessence by solving Einstein’s field equations in the presence of quintessential matter. A quintessence model comprising of scalar field which is interacting with cold dark matter has been discussed in \cite{mohseni2010wd} while taking the value of state parameter as $-1$, which is called vacuum energy or cosmological constant. The investigation of Hawking radiation and quasinormal modes (QNM) of charged black hole surrounded by quintessence has been done in \cite{saleh2011quasinormal}. In \cite{hong2019thermodynamics}, the validity of first law of thermodynamics and the entropy of the black hole has been studied while considering the thermodynamical variables and weak cosmic conjecture in the charged AdS black hole under the influence of quintessential dark energy. The cosmological constant has been treated as thermodynamical variable in \cite{yin2021stability}, to study the stability of horizon with pressure and volume for d-dimensional charged AdS black hole with strings and quintessence. Similarly, in \cite{minazzoli2012new}, the lagrangian for the perfect fluid case with a barotropic equation of state has been obtained. The result derived during this study has implications to a vast range of gravitational theories. The impact of quintessential dark energy in the action growth and butterfly velocity has been discussed in \cite{ghaffarnejad2020effects} and the interpretation of evolving quintessential dark energy has been analyzed according to Dark Energy Spectroscopic Instrument (DESI) data in \cite{tada2024quintessential, Andriot:2024sif}.

This study explores the impact of quintessence in modifying the transport properties of a string cloud corrected, back-reacted $\mathcal{N}=4$ thermal plasma under finite baryon potential. Initially, one endpoint of the string is fixed at the boundary, corresponding to the heavy quark, whereas the rest of the string stretches into the bulk gravitational background. As the quark moves through the plasma, the trailing string profile experiences the energy dissipation due to the drag force. The nature of the drag force in relation to temperature, velocity, baryon potential, normalization constant related to density of quintessence and string cloud density is examined. It has been noted that when all the parameters are increased, the probe quark experiences an increase in drag force. The combined effects of heavy quark back-reaction, finite baryon potential, quintessential density, the thermal agitation and damping of the plasma medium leads to an increase in the heavy quark drag force on the heavy probe quark. Futher, the drag force is found to be significant at higher velocity and temperature due to medium iteration with the presence of quintessence.

The jet quenching parameter, which provides a measure of the energy loss of a heavy $q\bar{q}$ pair traversing a thermal plasma, is systematically investigated as a function of string cloud density, baryon potential, quintessential density and temperature. The jet quenching parameter is found to enhanced as the string cloud density, temperature, baryon potential and quintessential density are increased. Similarly, at higher temperature in presence of quintessence, the medium effect is all-important leading to enhancement of jet quenching.

The screening length of a moving $q\bar{q}$ pair has been investigated for perpendicular and parallel configurations and observed that, the parallel setup's screening length is greater than the perpendicular's setup. Hence, in perpendicular orientations, the bound state of $q\bar{q}$ pair is easily screened.

The layout of the literature as follows: in section \ref{Background}, we write down the bulk action and its metric solution. In section \ref{Drag}, the drag force for heavy quark has been studied. In section \ref{Jet quenching}, the jet quenching parameter associated with the $q\bar{q}$ pair is examined. In section \ref{Screening Length} we discuss the screening length. In subsections \ref{Perpendicular case} and \ref{Parallel Case}, we examine the perpendicular and parallel configurations of the $q\bar{q}$ pair to the direction of motion, respectively. Finally, in section \ref{conclusion}, we summarize our outcomes, limitations and future works.

\section{Bulk Spacetime}\label{Background}
For the five-dimensional spacetime, the bulk action of an RN-AdS black hole with string cloud and quintessence dark energy is given by the following expressions \cite{hong2019thermodynamics, Chabab:2020ejk, Yin:2021fsg},
\begin{equation}\label{Action 1}
I=-\frac{1}{16 \pi G_{5}}\int d^5 x (\sqrt{-g}\left[R-2\Lambda-F^{\mu \nu} F_{\mu \nu}\right]+\mathcal{L}_{q})+I_{SC},
\end{equation}
where, 
\begin{equation}\label{Action for String}
I_{SC}=-\frac{1}{2} \sum_{i} \mathcal{B}_{i} \int d^2 \xi \sqrt{\lvert h_{ab} \rvert}  h^{ab} \partial_{a} X^{\mu} \partial_{b} X^{\nu} g_{\mu \nu},
\end{equation}
represents the action for string, $G_{5}$ denotes the gravitational constant, $R$ is the Ricci scalar and $\Lambda$ denotes cosmological constant. The Maxwell filed strength tensor is $F^{\mu \nu}$, $\mathcal{B}_{i}$ is the tension of the $i^{\text{th}}$ string, $h_{ab}$ denotes the worldsheet metric and $g_{\mu \nu}$ the background bulk metric.

In action (\ref{Action 1}), the term $\mathcal{L}_{q}$ represents the Lagrangian of quintessence for a barotropic perfect fluid, which is given as \cite{minazzoli2012new}, 
\begin{equation}
\mathcal{L}_{q}=-\rho_{q}c^2\left[1+\omega_q ln\left(\frac{\rho_{q}}{\rho_{0}}\right)\right],
\end{equation}
where $c$ denotes the speed of light and here we set it as one, $\rho_{0}$ is the integration constant, state parameter $\omega_{q}$ corresponds to the barotropic index \cite{hong2019thermodynamics} for the perfect fluid and $\rho_{q}$ represents the quintessential energy density and for a five-dimensional spacetime it is defined as,
\begin{equation}
\rho_q=-\frac{3\omega_q \alpha}{r^{4(\omega_q +1)}}.
\end{equation}
The parameter $\alpha$ is taken to be positive and quantifies the density of the quintessence surrounding the spacetime. The equation of motion is obtained by varying the action (\ref{Action 1}) with respect to the bulk metric $g_{\mu\nu}$ as,
\begin{equation}
R_{\mu\nu}-\frac{1}{2}Rg_{\mu\nu}+\Lambda g_{\mu\nu}=T^{(EM)\mu\nu}+8\pi G_{5}\left( T^{(SC)}_{\mu\nu}+T_{\mu\nu}^{\mathcal{Q}}\right).
\end{equation}
The contribution of the electromagnetic field to the energy-momentum tensor is given by,
\begin{equation}
T^{(EM)}_{\mu\nu}=2 F_{\mu}^{\lambda} F_{\nu\lambda}-\frac{1}{2}g_{\mu\nu}F^2,
\end{equation}
the stress-energy tensor of the string cloud is expressed as,
\begin{equation}\label{EMT String}
  T^{(SC)\mu\nu}=-\sum_{i}\mathcal{B}_{i}\int d^2 \xi \frac{1}{\sqrt{|g_{ab}|}} \sqrt{|h_{ab}|} h^{ab}\partial_{a}X^\mu \partial_{b}X^\nu \delta_{i}^{5}(x-X),
\end{equation}
and the energy-momentum tensor for quintessence $T_{\mu\nu}^{\mathcal{Q}}$ can be obtained by following the prescription defined in \cite{kiselev2003quintessence} as,
\begin{equation}
\left( T_{t}^t\right)_q= \left(T_{r}^r \right)_q=\rho_q=-\frac{3 \omega_q \alpha}{r^{4\omega_q+4}},
\end{equation}
\begin{equation}
\left( T_{x_i}^{x_i}\right)_q=-\frac{1}{3} \rho_{q}(4\omega_q+1), i=(1,....,n-1).
\end{equation}
The delta function in equation (\ref{EMT String}) describes the source of the divergences associated with the presence of strings. Assuming that all strings possess a uniform tension $\mathcal{B}$, the corresponding string cloud density can be expressed as \cite{chakrabortty2011dissipative},
\begin{equation}
  a(x)=\mathcal{B} \sum_{i} \delta_{i}^{3}(x-X_{i}).
\end{equation}
In the static gauge defined by $t=\xi^0$ and $r=\xi^1$, the non-zero components of the energy momentum tensor are obtained as \cite{chakrabortty2011dissipative},
\begin{align}\
  T^{tt}=-\frac{a g^{tt}}{r^3}, \\
  T^{rr}=-\frac{a g^{rr}}{r^3},
\end{align}
the parameter $a$ characterizes the average density associated with the string tension and can be expressed as \cite{chakrabortty2011dissipative},
\begin{equation}
a(x) = \frac{1}{V_{3}}\int a(x) d^{3}x=\frac{T}{V_{3}} \sum_{i=1}^{N} \int \delta_{i}^{3} (x-X_i)d^{(3)} x=\frac{T}{V_{3}}\sum_{i=1}^{N}1=\frac{\mathcal{B} N}{V_{3}},
\end{equation}
where $V_{3}$ is the $3$-dimensional spatial volume and $N$ is the number of strings. We focus on the limit $V_{3}$ and $N \to \infty$ with the density $N/V_{3}$ held constant. Assuming there is no interaction between the quintessence and the cloud of strings, this allows us to treat their combined energy-momentum tensor as a simple linear superposition, expressed as,
\begin{equation}
T_{t}^t=T_{r}^r=\rho_q+\frac{a}{r^3},
\end{equation}
\begin{equation}
T_{x_i}^{x_i}=-\frac{1}{3} \rho_{q}(4\omega_q+1), i=(1,....,n-1).
\end{equation}
Taking this mass–energy content into account, one can employ a static spherically symmetric metric background, expressed as,
\begin{equation}\label{SS metric}
ds^2=-f(r) dt^2+\frac{1}{f(r)}dr^2+r^2 \Omega_{3}^2,
\end{equation}
with $f(r)$,
\begin{equation}\label{My Fr}
f(r)=1+\frac{q^2}{r^4}-\frac{m}{r^2}-\frac{\alpha}{r^{4\omega_q +2}}+\frac{r^2}{l^2}-\frac{16\pi G_{5}a}{3r}, 
\end{equation}
where $q$ denotes the Maxwell charge, $l$ represents the AdS radius and $m$ as the integration constant analogous to the mass of the black hole. As for $\alpha$, it is a positive parameter, setting it to zero and dropping string and charge terms bring back the Schwarzschild solution.\\
Further, to study the heavy quark drag force, jet quenching parameter, screening length and binding energy, we follow the method presented in \cite{chakrabortty2011dissipative, chakrabortty2016back, Pokhrel:2024wht, Pokhrel:2025kxy, Pokhrel:2026dmp}. A coordinate transformation is performed where $r$ is being replaced by $u$, with the relation $r=\frac{l^2}{u}$. In this new form, $u=0$ denotes the boundary and $u_h$ marks the horizon. With this substitution in equation (\ref{My Fr}), we obtain the flat metric solution which is given by, 

\begin{equation} \label{Metric solution}
ds^2=f(u)\left[-h(u) dt^2+dx^2+dy^2+dz^2+\frac{du^2}{h(u)}\right],
\end{equation}
where, 
\begin{equation} \label{Equation 2}
f(u)=\frac{l^2}{u^2},
\end{equation}
\begin{equation}\label{Equation 3}
h(u)=1 + \frac{u^2}{l^2}-\frac{m}{l^6} u^4+\frac{q^2}{l^{10}}u^6-\frac{\alpha}{l^{8\omega_q+6}} u^{4\omega_q+4}-\frac{16 \pi G_{5}a}{3 l^4}u^3.
\end{equation}
The coordinate $u$ serves as the radial coordinate of the bulk spacetime, with the conformal AdS boundary located at $u=0$. The Hawking temperature  $T$ can be evaluated using the above equations (\ref{Equation 2}) and (\ref{Equation 3}), which yields \footnote{In this paper for plotting the graphs, we have normalized the parameters using a characteristics cosmological length scale l as, \newline{a$\rightarrow$$\frac{a}{l}$, q$\rightarrow$$\frac{q}{l^2}$, $u_h$$\rightarrow$ $\frac{u_h}{l}$ and $\alpha\rightarrow\frac{\alpha}{l^4}$}, such that, \newline $\Phi(q, u_h$) $\rightarrow$ $\Phi(\frac{q}{l^2}, \frac{u_h}{l})$, T($u_h$, a, $\Phi(q, u_h)$, $\alpha$) $\rightarrow$ T($\frac{u_h}{l}$, $\frac{a}{l}$, $\Phi(\frac{q}{l^2}$, $\frac{u_h}{l}$), $\frac{\alpha}{l^4}$). The cosmological length scale ($l$), speed of light ($c$) and $8\pi G_5$ are set to unity throughout the graphical analysis.}, 
\begin{equation}
T=\frac{l^4(12-9 \alpha u_h)+2l^2 u_h^2 \left(3-4 \Phi^2\right)-16\pi a G_5 u_h^3}{12 \pi  l^4 u_h}.
\end{equation}
The Maxwell charge and baryon potential is related by smooth standard relation which is given by, 
\begin{equation}
\Phi=\frac{\sqrt{3}}{2} \left( \frac{qu_{h}^2}{l^4}\right),
\end{equation}
here, $u_{h}$ is defined as $h(u=u_{h})=0$ and represents the position of the black hole horizon.

In five dimension, the physically relevant range of state parameter of quintessence $\omega_q$ must be  $-1< \omega_q <-\frac{1}{4}$ to be candidate of dark energy.  When $\omega_{\Lambda}=-1$, the scenario is referred as vacuum energy or cosmological constant $\Lambda$ \cite{mohseni2010wd}, which is the simplest form of dark energy. While exploring this candidate of dark energy, it is often not technically quintessence, which is dynamic, but this limit is included because quintessence can imitate a cosmological constant in the limit where the scalar field evolves very slowly \cite{tsujikawa2013quintessence}. For this work, we are interested to work while taking the typical value of state parameter $\omega_q=-\frac{3}{4}$  to achieve a constant accelerated expansion, $0<v<1$, $a\geq0$, $\Phi \geq 0$, $\alpha \geq 0$ and positive branch of Hawking temperature to analyze the nature and response of heavy quark drag force, jet quenching parameter, screening length and binding energy of $q\bar{q}$ pairs.

\section{Heavy Quark Drag Force}\label{Drag}
This section is devoted to the study the drag force experienced by a heavy external probe quark traveling with constant velocity through a plasma described holographically by a charged AdS black hole in the presence of string cloud and quintessential dark energy component. From the holographic perspective, we analyze the corresponding four dimensional strongly coupled gauge theory residing on the flat boundary of the five dimensional bulk spacetime.

When the boundary quark moves, it loses momentum which flows along the string connecting the boundary to the horizon in the bulk geometry. This loss of momentum causes resistance, which creates the drag or dissipative force on the probe string. The motion of these dangling string is given by conventional Nambu-Goto action,
\begin{equation} \label{Nambu-goto action}
S_{NG}=-\frac{1}{\kappa} \int d^2\sigma\sqrt{-det(g_{\mu\nu} \partial_\alpha X^\mu \partial_\beta X^\nu)},
\end{equation}
for the later convenience, we use $\kappa=2\pi \alpha'$, where $\alpha'$ is associated with the string tension and $X^\mu$ or $X^\nu$ are the world-sheet coordinates. The world-sheet is parameterized by setting $\tau=t$ and $\sigma=u$ and the ansatz that describe the unidirectional behavior of the string moving with constant velocity $v$ in the $x$ direction is considered as,
\begin{equation}
x=vt+\xi(\sigma),
\end{equation}
where, $\xi(u)$ rely on the radial coordinate of the bulk geometry. The factor $\xi(u)$ appears because of the  dangling profile of the string with $\xi(u=0)=0$. Further, we opt to use the static gauge and set the following boundary conditions, 
\begin{equation}
X^\mu(\tau, \sigma)=(t=\tau, u=\sigma, y=0,z=0).
\end{equation}
The resulting action of the string with the above static gauge and boundary conditions can be expressed as,
\begin{equation}
S_{NG}=-\frac{1}{\kappa} \int dtdu \sqrt{\frac{f(u)^2}{h(u)} \left(h(u)+h(u)^2 \xi'^2-v^2\right)}.
\end{equation}
The prime $(')$ in the above equation denotes the derivatives with respect to radial coordinate $u$. From the above equation, the corresponding Lagrangian density can be written as, 
\begin{equation}
\mathcal{L}=-\frac{1}{\kappa} \sqrt{\frac{f(u)^2}{h(u)} \left(h(u)+h(u)^2 \xi'^2-v^2\right)}.
\end{equation}
It is clear from the above expression that the action does not explicitly depend on $\xi$, the corresponding conjugate momentum is conserved and can be expressed as, 
\begin{equation}
\Pi_{\xi}=\frac{\partial \mathcal{L}}{\partial \xi'}=-\frac{1}{\kappa} \frac{f(u)^2 h(u)}{\sqrt{g_{\mu\nu} \partial_\alpha X^\mu \partial_\beta X^\nu}} \xi'.
\end{equation}
After simple mathematical formulations and rearrangement the resulting terms, we obtain $\xi'$ as,

\begin{equation}
\xi'=\pm \frac{\kappa \Pi_{\xi}}{f(u)h(u)} \sqrt{\frac{h-v^2}{h-(\kappa)^2 \frac{\Pi_{\xi}^2}{f(u)}}} \label{Value of xi}
\end{equation}
To resolve the sign ambiguity, \(\xi'\) needs to be positive to represent a string trailing behind the external quark, rather than ahead of it. If \(\Pi_\xi\) is positive, the sign in equation (\ref{Value of xi}) should be (\(+\)). Hence, we restrict our analysis to the positive sign, since it ensures that the external probe quark maintains the trailing profile. To ensure that $\xi$ remains real, the expression under radical must vanish simultaneously at the same radial position $u_v$, leading to the following constraints, 
\begin{equation}
h(u_v)-v^2=0,
\end{equation}
\begin{equation}
h(u_v)f(u_v)^2-(\kappa)^2 \Pi_{\xi}^2=0.
\end{equation}
Solving the above two constraints, we can determine the value of $\Pi_\xi$ and can be expressed as, 
\begin{equation}
\Pi_\xi=\pm \frac{1}{\kappa} \frac{v l^2}{u_{v}^2}.
\end{equation}
It has already been stated that in \cite{gubser2006drag}, the dissipative force corresponds to the momentum loss of the boundary external probe quark during its interaction with the medium. In AdS/CFT conjecture, this momentum loss is described by the string’s momentum flow from the boundary to the horizon. Using the conservation of the world-sheet current, the drag force due to this current flow can be written as,
\begin{equation}
F= -\frac{1}{\kappa} \frac{v l^2}{u_{v}^2}. \label{Dissipative}
\end{equation}
The equation (\ref{Dissipative}) can be written in the form of  boundary gauge theory parameters, this can be done by using the AdS/CFT relation,
\begin{equation}
g^{2}_{YM} N= \frac{l^4}{\alpha^{'2}}, 
\end{equation}
where, $g^2_{YM}$ is the Yang-Mills gauge coupling while $N$ represents the order of the gauge group. Hence, the dissipative force equation (\ref{Dissipative}) takes the form,
\begin{equation}
F=-\frac{\sqrt{g^2_{YM}N}}{2\pi} \left(\frac{v}{u^2_{v}}\right).
\end{equation}
The dissipative force is determined by the solution $u_{v}$ of the equation,
\begin{equation}
h(u_{v})-v^2= 1 + \frac{u_v}{l^2} + \frac{q^2 u_{v}^6}{l^{10}}-\frac{m u_{v}^4}{l^6}-\frac{16\pi G_5 a u_{v}^3}{3 l^4}-\alpha u_{v}-v^2=0.
\end{equation}
The analytical solution for $u_v$ of above polynomial will be difficult to obtain; however, it can be determined numerically. Furthermore, the numerical solution for $u_v$ can be expressed in terms of the baryon potential, temperature, string density, velocity and quintessential density. Accordingly, the heavy quark drag force is given by,
\begin{equation}
F=-\frac{\sqrt{g^2_{YM}N}}{2\pi} \left(\frac{v}{u^2_{v}(T, \Phi, a, \alpha)}\right). \label{Final Dissipative}
\end{equation}
We now examine the dependence of the heavy quark drag force given by equation (\ref{Final Dissipative}), on temperature, baryon potential, string cloud density, velocity of the external probe quark and quintessential density.
\begin{figure}[h!]
    \centering
    \begin{subfigure}{0.49\textwidth}
        \centering
        \includegraphics[width=\linewidth]{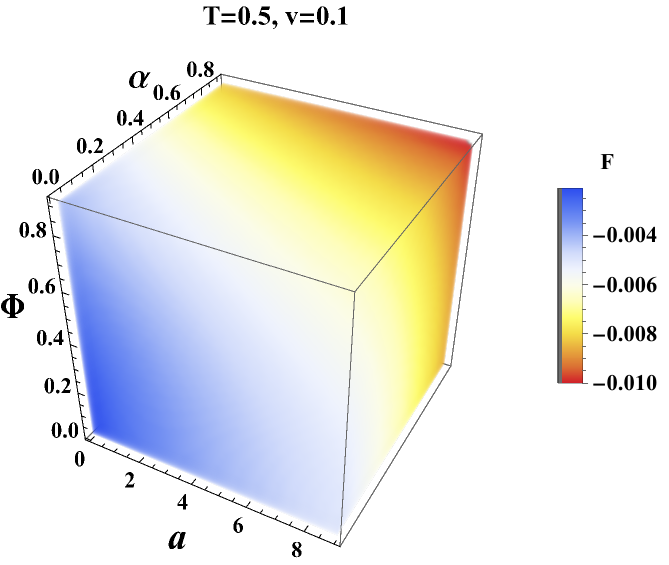} 
        \caption{}
    \end{subfigure}
    \hfill
    \begin{subfigure}{0.49\textwidth}
        \centering
        \includegraphics[width=\linewidth]{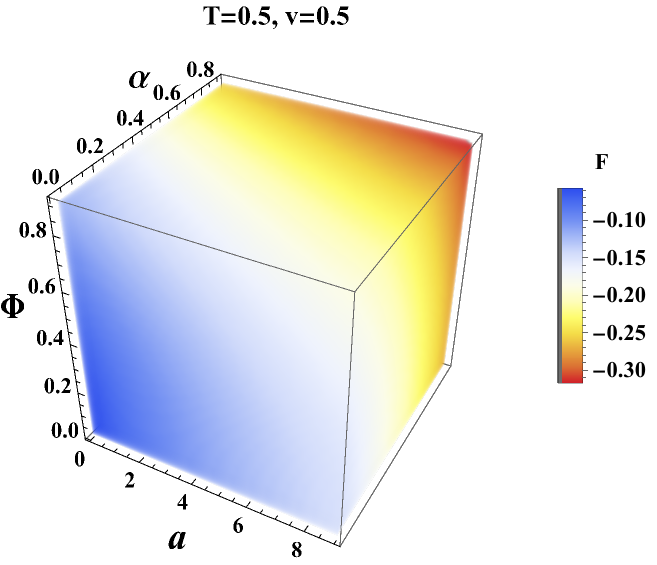} 
        \caption{}
    \end{subfigure}
    \hfill
    \begin{subfigure}{0.49\textwidth}
        \centering
        \includegraphics[width=\linewidth]{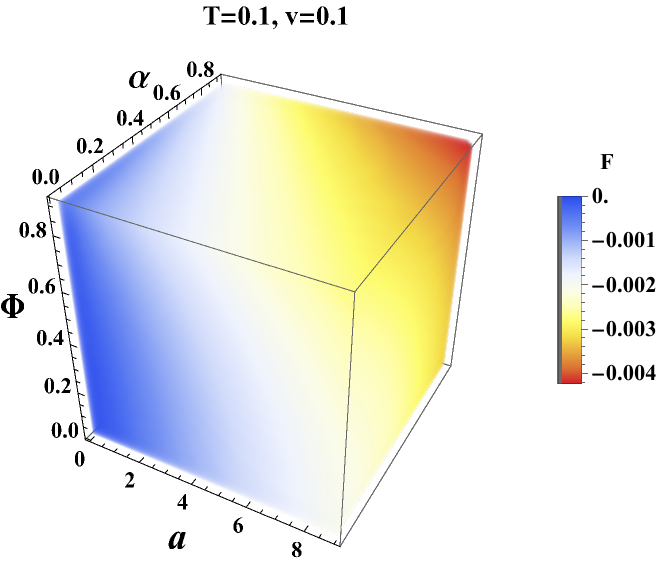} 
        \caption{}
    \end{subfigure}
    \begin{subfigure}{0.49\textwidth}
        \centering
        \includegraphics[width=\linewidth]{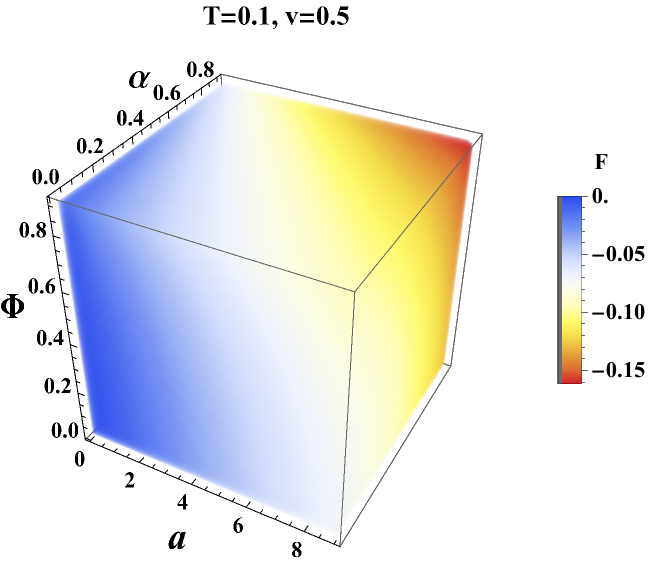} 
        \caption{}
    \end{subfigure}
    \caption{Density plots showing the dissipative force $F$ as a function of baryon potential, string cloud density and quintessential density. (a) corresponds to high temperature and low velocity; (b) shows high temperature and high velocity; (c) represents the low temperature with low velocity and (d) show the low temperature with high velocity.}
    \label{Drag_DensityPlots}
\end{figure}
Figure (\ref{Drag_DensityPlots}) illustrates the variation of the dissipative force with the parameters ($a, \alpha, \Phi$) across different probe velocities and temperatures. It is apparent that the heavy quark drag force grows with increasing temperature (progressing from bottom to top within each row) as well as with increasing probe velocity (from left to right across the columns). Moreover, an increase in string density, density of quintessence and baryon potential results in a corresponding enhancement of the dissipative force. This increase can be attributed to enhanced damping from the plasma, increased drag with string density $a$, baryon potential $\Phi$, temperature $T$ and density of quintessence $\alpha$ due to back reaction effects and the mitigating influence of plasma agitation. 
\begin{figure}[h!]
    \centering
    \begin{subfigure}{0.45\textwidth}
        \centering
        \includegraphics[width=\linewidth]{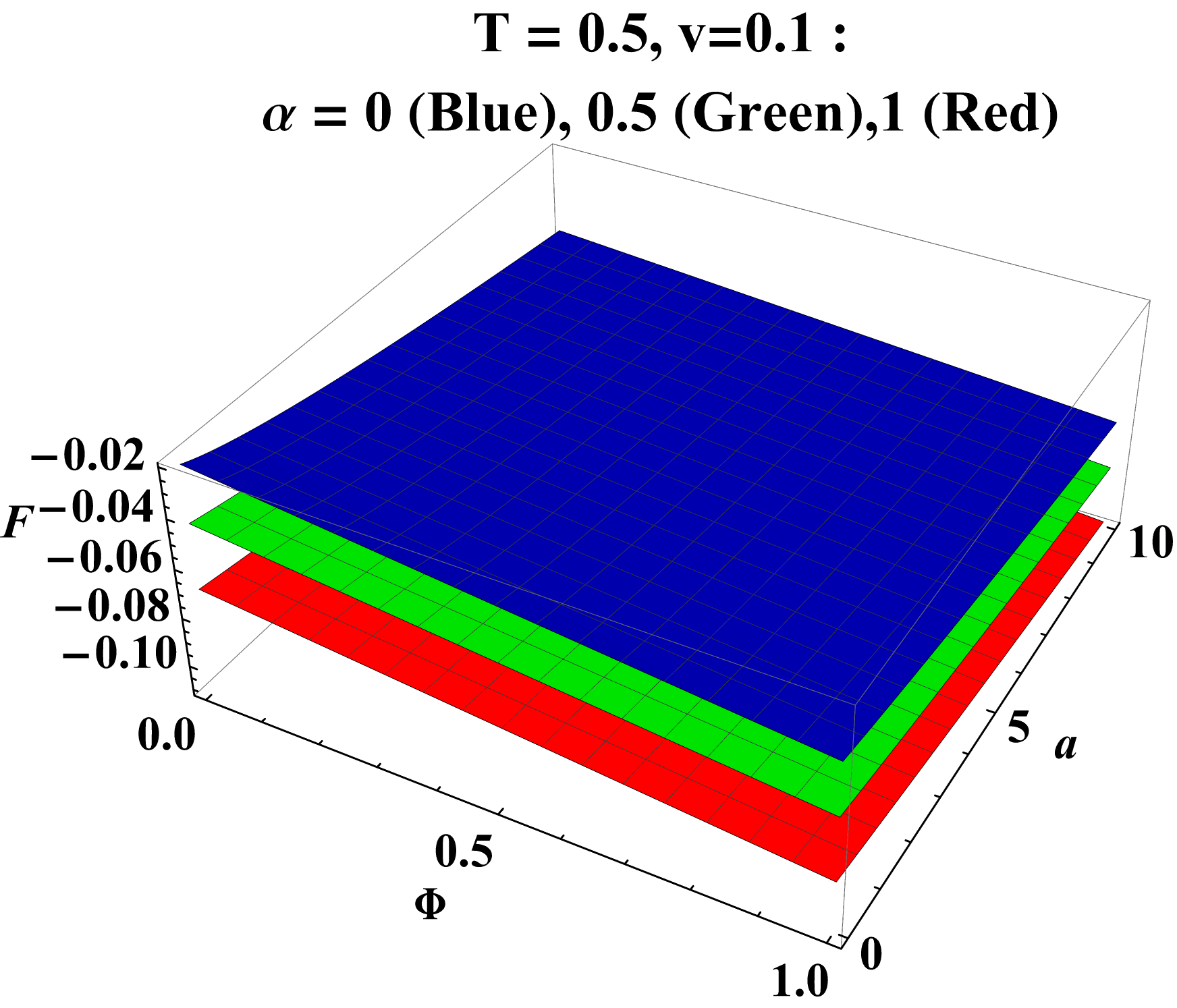} 
        \caption{}
    \end{subfigure}
    \hfill
    \begin{subfigure}{0.45\textwidth}
        \centering
        \includegraphics[width=\linewidth]{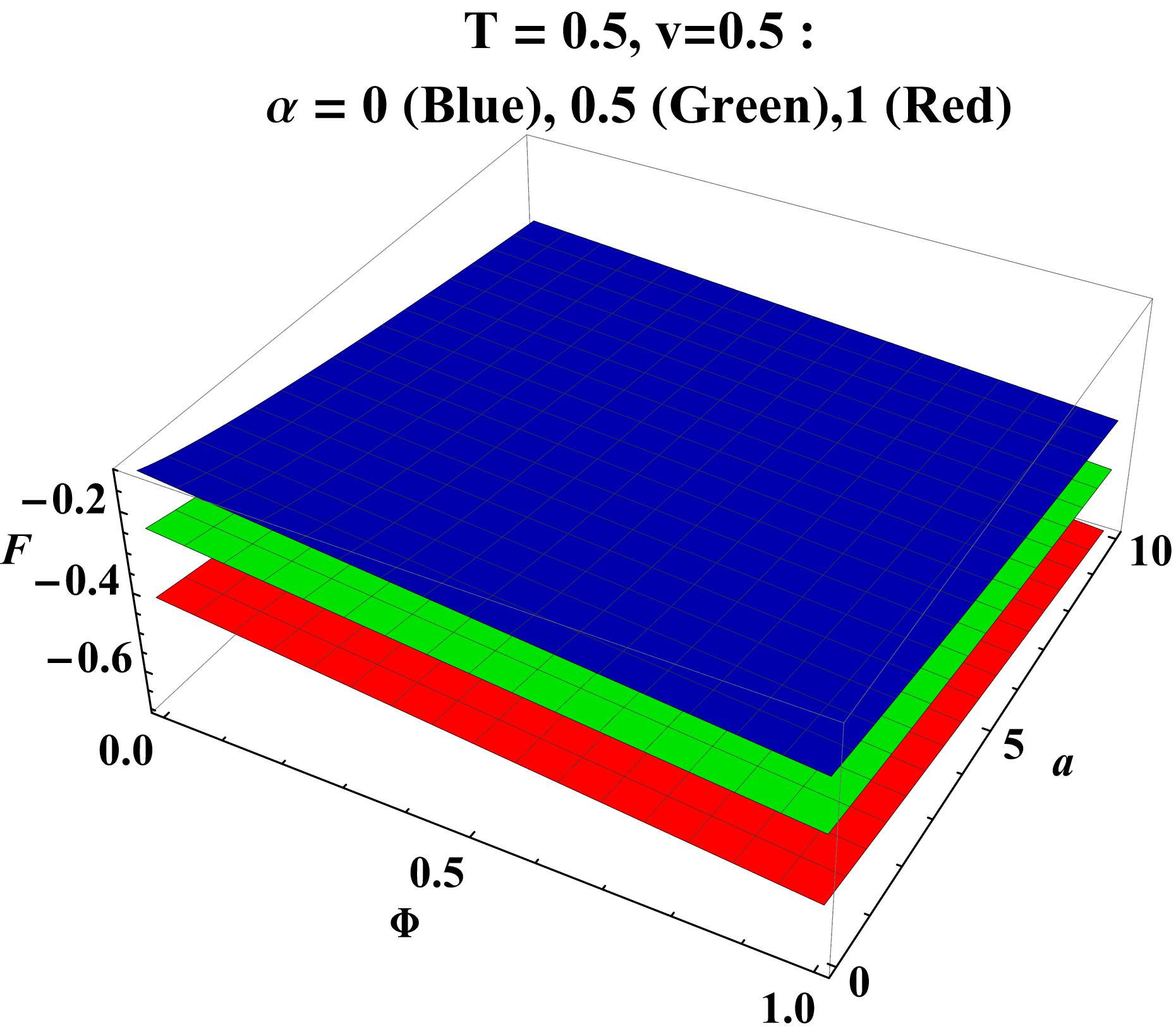} 
        \caption{}
        \label{figure_1}
    \end{subfigure}
    \hfill
    \begin{subfigure}{0.5\textwidth}
        \centering
        \includegraphics[width=\linewidth]{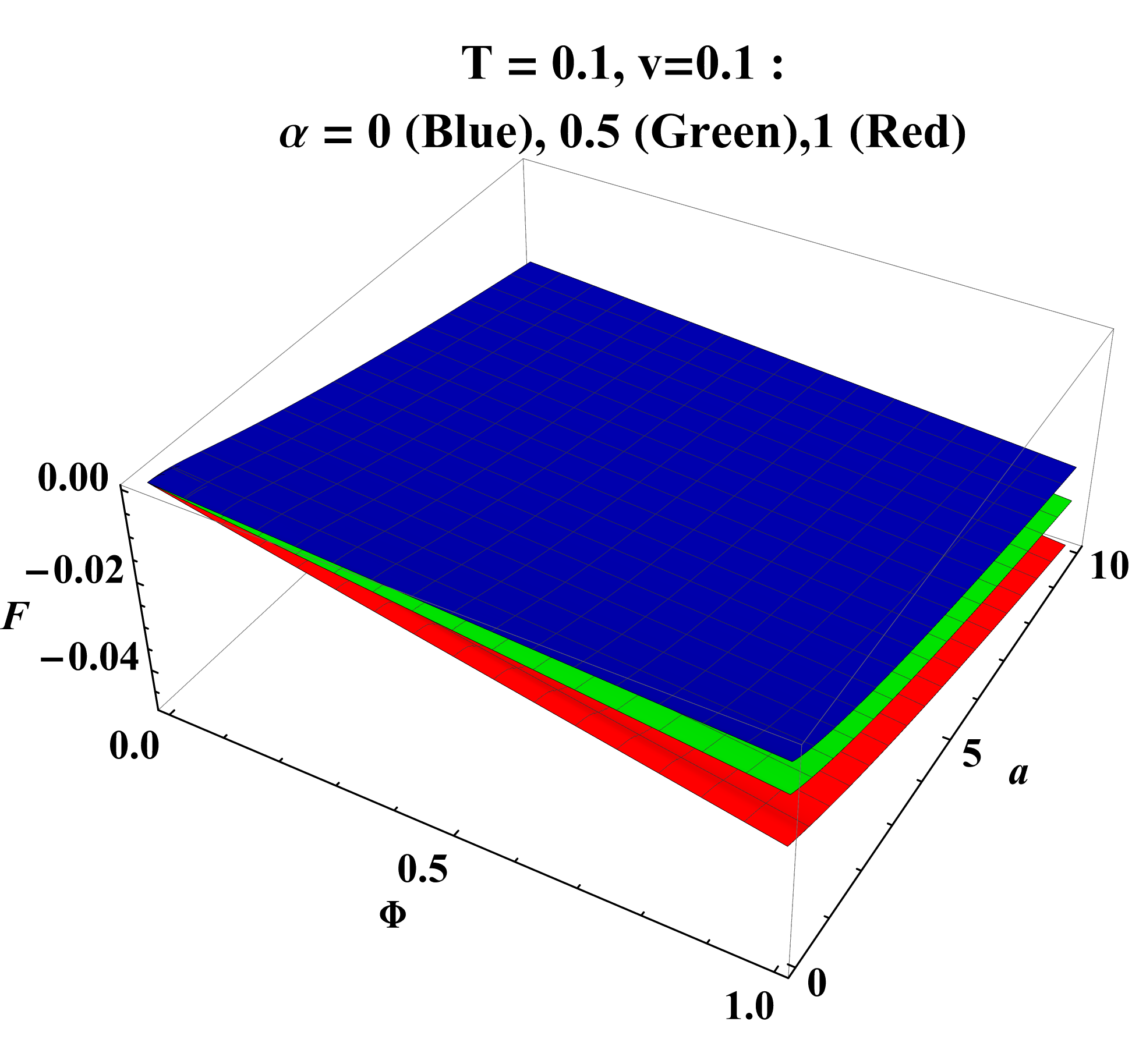} 
        \caption{}
        \label{figure_1}
    \end{subfigure}
    \begin{subfigure}{0.45\textwidth}
        \centering
        \includegraphics[width=\linewidth]{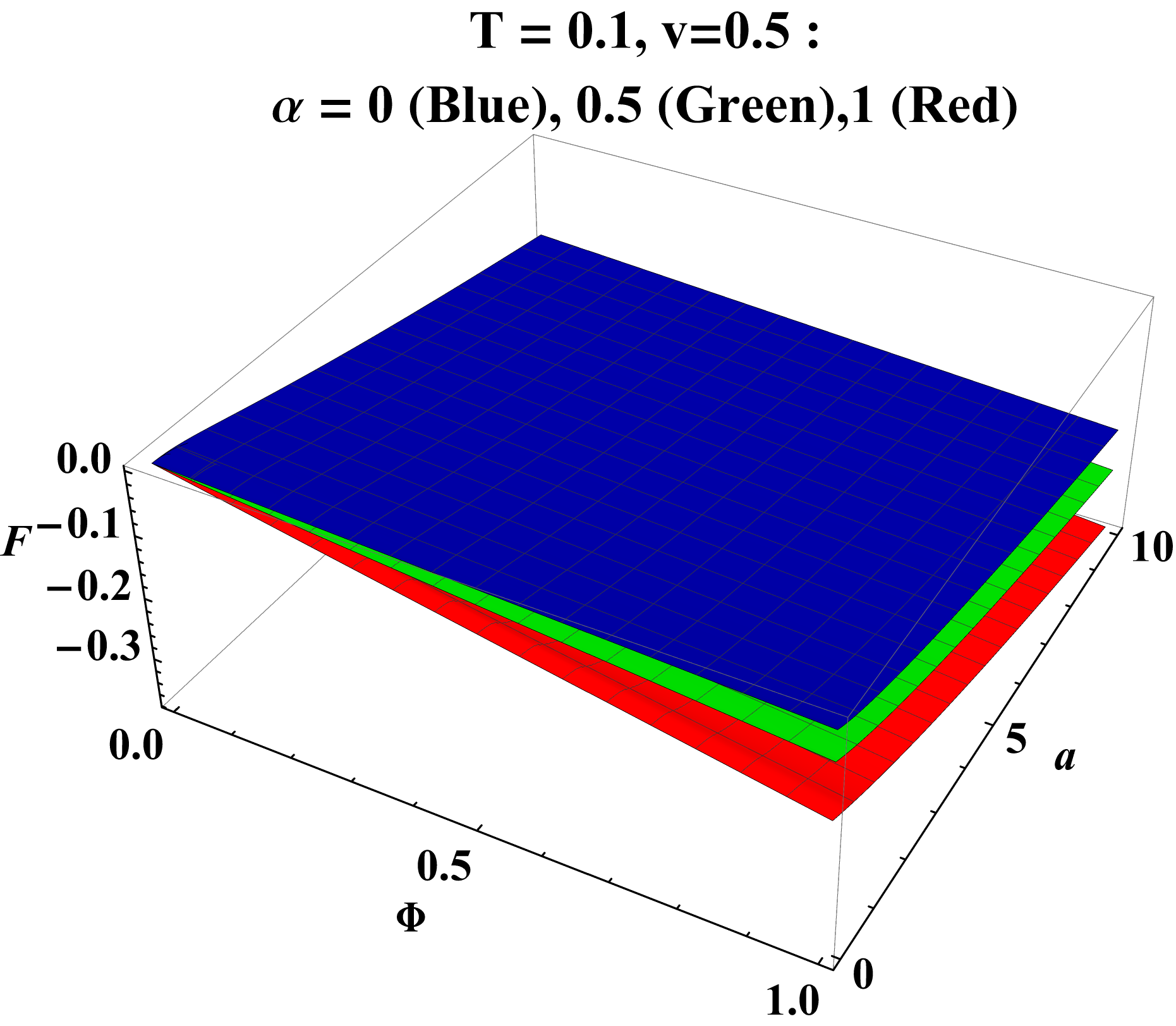} 
        \caption{}
        \label{figure_1}
    \end{subfigure}
    \caption{Plots showing the dissipative force ($F$) with different sets of parameter for various densities of quintessence.}
    \label{Drag_3D}
\end{figure}
From figure (\ref{Drag_3D}), it is evident that at higher temperature and velocity quintessence's effect is stronger due to enhancement of medium interactions, leading to more resistive motion of the heavy quark.

\section{Jet Quenching Parameter}\label{Jet quenching}
\begin{figure}[h!]
    \centering
    \begin{subfigure}{0.46\textwidth}
        \centering
        \includegraphics[width=\linewidth]{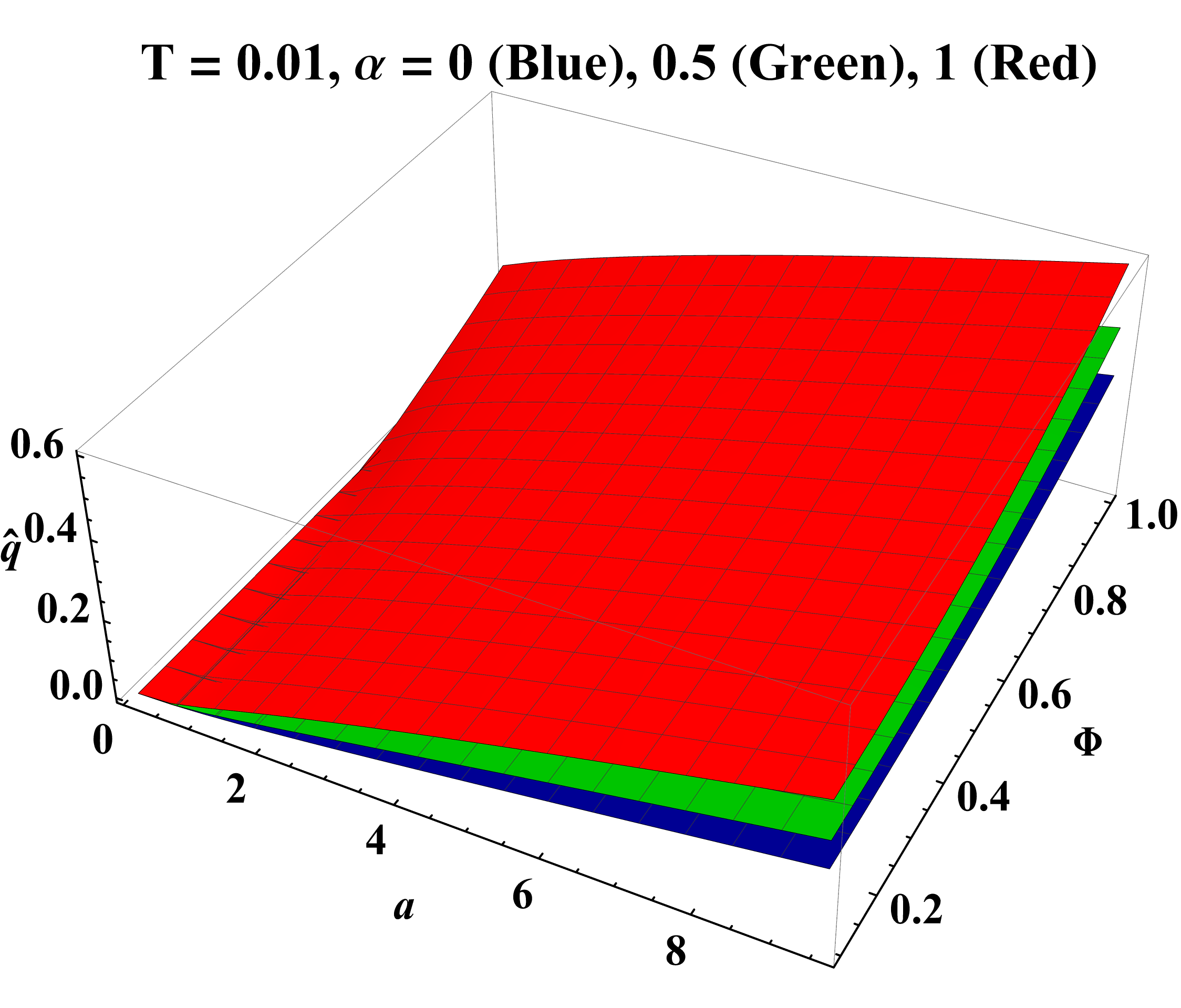} 
        \caption{}
    \end{subfigure}
    \hfill
    \begin{subfigure}{0.46\textwidth}
        \centering
        \includegraphics[width=\linewidth]{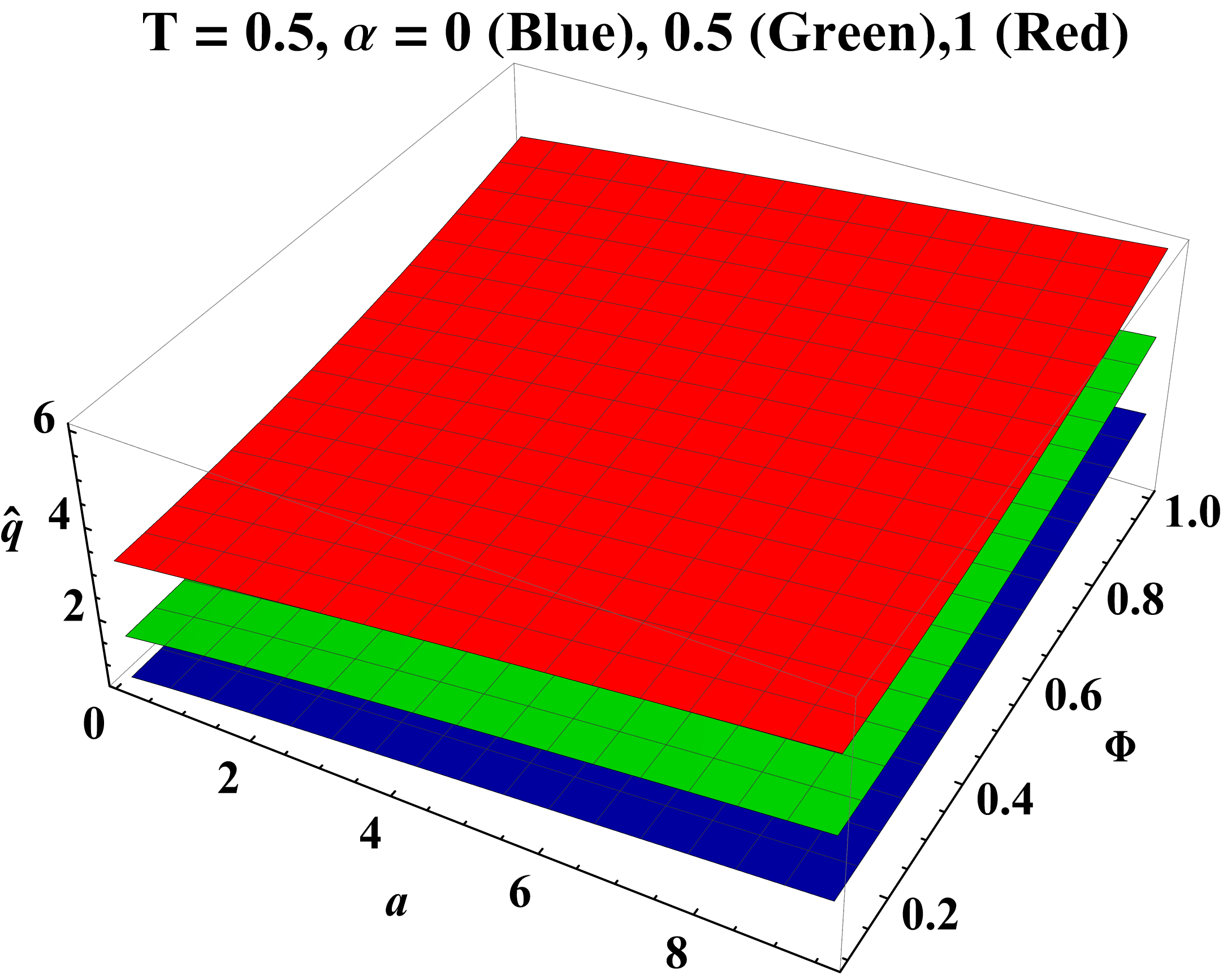} 
        \caption{}
    \end{subfigure}
    \caption{Plots showing the behavior of jet quenching parameter at low temperature and high temperature for different densities of quintessence.}
    \label{Jet_3D}
\end{figure}

In this section, following the holographic methods outlined in \cite{liu2006calculating, chakrabortty2016back, Pokhrel:2024wht, Pokhrel:2025kxy}, we evaluate and analyze the jet quenching parameter $\hat{q}$ within the strongly coupled plasma dual to the RN-AdS black hole with string cloud and quintessence.  Since $\hat{q}$ quantifies the medium-induced energy loss of energetic partons, its study offers valuable insight into the transport properties of the plasma. Physically, jet quenching describes the energy loss of heavy quarks carrying large transverse momentum as they traverse a medium at finite temperature. In field-theoretic terms, the jet quenching parameter can be extracted from the expectation value of a light like Wilson loop in the adjoint representation as \cite{liu2006calculating},
\begin{equation}\label{Jet_1}
\langle W^A(\mathcal{C}) \rangle=\exp\left(-\frac{1}{4 \sqrt{2}} \hat{q} L^- L^2\right). 
\end{equation}
The Wilson loop $\mathcal{C}$ is characterized by the separation length $L$ of the $q\bar{q}$ pair and $L^-$ represents its extension along the light-cone of the boundary gauge theory. For a $q\bar{q}$ pair separated by a distance $L$ in this light-cone direction, the strong coupling nature of the gauge theory makes it highly challenging to calculate the expectation value of the light-like Wilson loop, as no systematic computational framework currently exists. The AdS/CFT framework, however, provides a way forward by allowing this expectation value to be computed through the following holographic relation,
\begin{equation}\label{Jet_2}
\langle W^F(\mathcal{C}) \rangle=\exp(i S_{NG}(\mathcal{C})). 
 \end{equation}
Here, $S_{NG}(\mathcal{C})$ denotes the Nambu–Goto action of a fundamental string with endpoints attached on the boundary given in equation (\ref{Nambu-goto action}), which holographically corresponds to a $q\bar{q}$ pair in the boundary theory. From the identity of group theory,  $Tr_{Adj}=Tr^2_{Fund}$, the connection between the expectation values of Wilson loops in the fundamental and adjoint representations can be obtained as,
\begin{equation} \label{Jet_3}
\langle W^F(\mathcal{C})\rangle^2 =\langle W^A(\mathcal{C})\rangle.
\end{equation}
Combining equations $(\ref{Jet_1})$, $(\ref{Jet_2})$ and $(\ref{Jet_3})$, the jet quenching parameter $\hat{q}$ can be obtained as, 
\begin{equation}
\hat{q}=- \frac{8\sqrt{2} i}{L^- L^2} (S_{NG}-S_{0}),
\end{equation}
where, $S_{0}$ is the self-energy term corresponding to the total mass of the isolated $q\bar{q}$ pair. To evaluate the action, the background metric (\ref{Metric solution}) is rewritten in light-cone coordinates using the relation,
\begin{align}
 x^\pm=\frac{t\pm x}{\sqrt{2}}.
\end{align}
Using the above coordinates, the metric solution (\ref{Metric solution}) can be expressed as, 
\begin{equation}
ds^{2} = f(u) \left[ -(1 + h(u)) dx^+ dx^- + \frac{1}{2} (1 - h(u)) \left( dx^{+2} + dx^{-2} \right) + dy^2 + dz^2 + \frac{du^2}{h(u)} \right].
\end{equation}
We adopt the static gauge $\tau = x^-$ with $0 \leq x^- \leq L^-$ and $\sigma = y$ with $-\tfrac{L}{2} \leq y \leq \tfrac{L}{2}$. The $q\bar{q}$ pair is located at $y = \pm \tfrac{L}{2}$ on the plane with fixed $x^+$ and $z$. Under these gauge choices and in the limit $L^- \gg L$, the string profile depends only on the radial coordinate, $u = u(y)$. The corresponding Nambu–Goto action describing the dynamics of the external probe string is then given by equation (\ref{Nambu-goto action}). Within the context of the dual theory, we utilize a static gauge mentioned above and boundary conditions to obtain the string action as,
\begin{equation}\label{Jet_action}
S_{NG}=\frac{i L^-}{\kappa}\int_{0}^{\frac{L}{2}} dy f(u)\sqrt{(1-h)(1+\frac{u'^2}{h}}).
\end{equation}
We define $u'$ through the following representations (\ref{Value of udash}). In addition to that, the above action is independent of $y$, the corresponding Hamiltonian equation can be expressed as,
\begin{equation}
\frac{\partial \mathcal{L}}{\partial u'} u'-\mathcal{L}=\mathbf{E}.
\end{equation}
Here, $\mathbf{E}$ denotes the constant of motion and $\mathcal{L}$ is the integrand of equation (\ref{Jet_action}). The equation of motion for $u$ is derived by evaluating the corresponding Lagrangian density which takes the form,
\begin{equation}\label{Value of udash}
 u'=\sqrt{h(u)\left[ \frac{f(u)^2[1-h(u)]}{\mathbf{E}^2}-1\right]}.
\end{equation}
We adapt the integral of equation (\ref{Jet_action}) to the variable $u$ and the limits of integration are fixed by the boundary conditions imposed on the hanging string along the radial direction. The boundary conditions are given by $u(\pm\frac{ L}{2}) = 0$ at the string endpoints and $u'(0) = 0$ at the midpoint, the latter reflecting the turning point of the string. Applying the midpoint condition ($u'(0) = 0$) to equation (\ref{Value of udash}) yields a pair of subsequent conditions as,
\begin{equation}
h(u)=0,
\end{equation}
and
\begin{equation}
h(u)=1-\frac{\mathbf{E}^2}{f(u)^2}.
\end{equation}
The string's motion exhibits two turning points: one at the horizon $h(u)=0$ and another, denoted as $u_c$, prior to the horizon, determined by $h(u) = 1 - \frac{\mathbf{E}^2}{f(u)^2}$. Further, the location of $u_{c}$ is influenced by the magnitude of $\mathbf{E}$. While $u'^2$ remains non-negative near $u_{c}$ and the horizon, it becomes negative in the region between the boundary and $u_c$, necessitating the exclusion of this interval. To ensure physical consistency, a cutoff at $u = \delta$, where $\delta > u_{c}$, is introduced, restricting the motion to the permissible range $\delta < u < u_h$. Finally, by taking the limit $\delta \to 0$, the dependence on this arbitrary cutoff is removed, enabling the reformulation of the string's action as,
\begin{equation} \label{Final jet action}
 S_{NG}=\frac{i L^-}{\sqrt{2} \pi \alpha'} \int_{\delta}^{u_{h}} du f \sqrt{\frac{1-h}{h}}\left[ 1-\frac{u^4 \mathbf{E}^2}{l^4(1-h)}\right]^{-\frac{1}{2}}. 
\end{equation}
The above action is divergent due to the inclusion of the self-energy of the $q\bar{q}$ pair. Holographically, this self-energy corresponds to the world-sheets of two independent straight fundamental strings extending from the boundary to the horizon. Adopting the gauge choice $x^- = \tau$ and $u = \sigma$, this contribution can be expressed as,
\begin{equation}\label{Final Self energy action}
S_{0}=\frac{i L^{-}}{\pi \alpha'} \int_{\delta}^{u_{h}} du \sqrt{g_{uu} g_{--}} .
\end{equation}
The self-contribution terms can be calculated straight forward from the background metric solution as,
\begin{equation}
S_{0}=\frac{i L^{-}}{\sqrt{2}\pi \alpha'}  \int_{\delta}^{u_{h}} du f\sqrt{\frac{1-h}{h}}.
\end{equation}
Now, we write the regularized action by simplifying the equations (\ref{Final jet action}) and (\ref{Final Self energy action}) as,
\begin{equation}
S_{NG}-S_{0}=\frac{i L^-}{\sqrt{2} \pi \alpha'} \int_{\delta}^{u_{h}} du f \sqrt{\frac{1-h}{h}}\left[ 1-\frac{u^4 \mathbf{E}^2}{l^4(1-h)}\right]^{-\frac{1}{2}} -\frac{i L^{-}}{\sqrt{2}\pi \alpha'}  \int_{\delta}^{u_{h}} du f\sqrt{\frac{1-h}{h}}.
\end{equation}
Further simplifying and solving the terms under the radical using binomial expansion, the final regularized action can be written as,
\begin{equation}
S_{NG}-S_{0} \equiv \frac{iL^- \mathbf{E}^2}{2\sqrt{2} \pi \alpha'} I_{1}, \label{Regularised equation}
\end{equation}
where, 
\begin{equation}
I_{1}= \int_{\delta}^{u_{h}} \frac{du}{f \sqrt{h(1-h)}}.
\end{equation}
We further express $\bf E $ as a function of the separation distance $L$ between the $q\bar{q}$ pair. This requires a preliminary calculation of the separation distance $L$, which can be obtained from equation (\ref{Value of udash}) which takes the form,
\begin{equation}
L=\int_{-\frac{L}{2}}^{\frac{L}{2} }dx=2\int_{\delta}^{u_{h}}  \frac{du}{\sqrt{h\left[\frac{f^2(1-h)}{\mathbf{E}^2}-1\right]}}.
\end{equation}
In the regime of small $q\Bar{q}$ pair separations $L$, a perturbative expansion of the constant $\bf E$ in powers of $L$ can be obtained by inverting the preceding equation. The leading-order term in this expansion, linear in $L$, provides an estimate for $\bf E$ as, 
\begin{equation}\label{Vlaue of E}
\mathbf{E}=\frac{L}{2 I_{1}}.
\end{equation}
Using equation (\ref{Vlaue of E}) in (\ref{Regularised equation}), the final expression takes the form,
\begin{equation}
S_{NG}-S_{0} \equiv \frac{i L^{-}L^2}{8\sqrt{2} \pi \alpha' I_{1}}.
\end{equation}
Thus, the associated jet quenching parameter can be written as,
\begin{equation}
\hat{q}=\frac{1}{\pi \alpha'} I_{1}.
\end{equation}
To express the jet quenching parameter in terms of gauge theory variables, we use the AdS/CFT relation that relates the Yang–Mills coupling $g^{2}_{YM}$ and the order of the gauge group $N$ with AdS radius $l$ and the string tension $\alpha'$ as,
\begin{equation}
\frac{l^4}{ \alpha'^2}=g^{2}_{YM}N
\end{equation}
The jet quenching parameter is given by,
\begin{equation}
\hat{q} = \frac{\sqrt{g^{2}_{YM} N}}{\pi \bar I_{1}(T, a, \Phi, \alpha)},
\end{equation}
where, 
\begin{equation}
\bar{I}_{1}=\int_{\delta}^{u_{h}(T, a, \Phi, \alpha)} \frac{u^2}{\sqrt{h(1-h)}}.
\end{equation}
We now examine the behavior of the jet quenching parameter with the temperature, string cloud density, baryon potential and quintessential density.
\begin{figure}[h!]
    \centering
    \begin{subfigure}{0.49\textwidth}
        \centering
        \includegraphics[width=\linewidth]{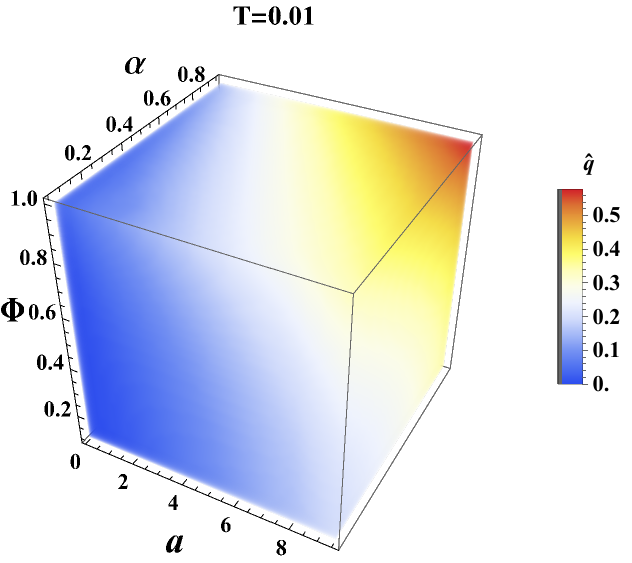} 
        \caption{}
    \end{subfigure}
    \hfill
    \begin{subfigure}{0.49\textwidth}
        \centering
        \includegraphics[width=\linewidth]{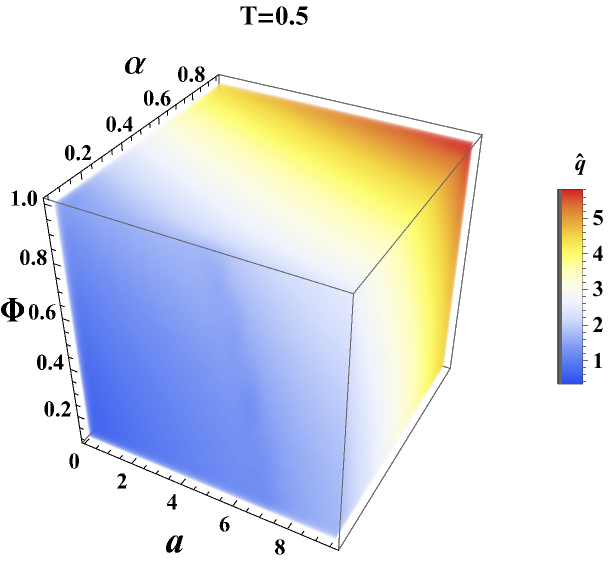} 
        \caption{}
    \end{subfigure}
    \caption{Density plot of $\alpha$ vs $a$ vs $\Phi$: (a) for $T=0.01$ and (b) for $T=0.4$.}
    \label{Jet_DensityPlots}
\end{figure}
From figure (\ref{Jet_DensityPlots}), the result indicate that the jet quenching parameter increases with increasing temperature, string cloud density, baryon potential and quintessential density. In addition to that, from figure (\ref{Jet_3D}), one can conclude that at low temperature, the increment of jet quenching parameter is less as compared to higher temperature considering the effect of quintessence. This enhancement of $\hat{q}$ signifies greater energy dissipation of the probe quark in the thermal medium, arising from stronger suppression of high transverse-momentum modes as these parameters increase.

\section{Screening Length} \label{Screening Length}
In this section, we study the screening length of the $q\bar{q}$ pair. In QGP, the screening length $L_s$ represents the maximum distance between a $q\bar{q}$ pair can maintain while remaining bound. When the separation between $q\bar{q}$ surpasses the critical distance $L_s$, the binding interaction is effectively screened by the surrounding quarks and gluons in the dense medium. This effectively shields the interaction between the $q\bar{q}$ pair, leading to their dissociation and the loss of their binding energy. A boost in the dual gravity background can be introduced to model a situation where the system under consideration is moving with a constant velocity $v$. This framework makes it possible to study how the motion of the system influences its dynamics, as described in the corresponding gravitational description, which can be expressed as follows \cite{chakrabortty2016back},
\begin{align}
dt=cosh(\eta)dt^*-sinh(\eta) dz^*  \notag \\
dz=-sinh(\eta) dt^*+cosh(\eta)dz^*,
\end{align}
where, $\eta$ is the rapidity parameter and can be represented by $\eta=tanh^{-1} (v)$. We consider the re-parameterisations of the background metric in equation (\ref{Metric solution}) which is obtained as,
\begin{multline}\label{Bulk}
ds^2 = f \bigg[ -\left(1 - \cosh^2(\eta) (1-h)\right) dt^{*2} 
+ \left(1 + (1-h) \sinh^2(\eta)\right) dz^{*2} \\
- 2(1-h) \cosh(\eta) \sinh(\eta) \, dt^* dz^* 
+ dx^2 + dy^2 + \frac{du^2}{h} \bigg].
\end{multline}
In the following subsections, we explore the dynamics of the $q\bar{q}$ pair under two distinct configurations: (a) with the $q\bar{q}$ pair oriented perpendicular to the direction of motion, and (b) with the $q\bar{q}$ pair oriented parallel to the direction of motion.

\subsection{Perpendicular Orientation} \label{Perpendicular case}
\begin{figure}[h!]
	\begin{subfigure}{.33\textwidth}
		\centering
		\includegraphics[width=1\linewidth]{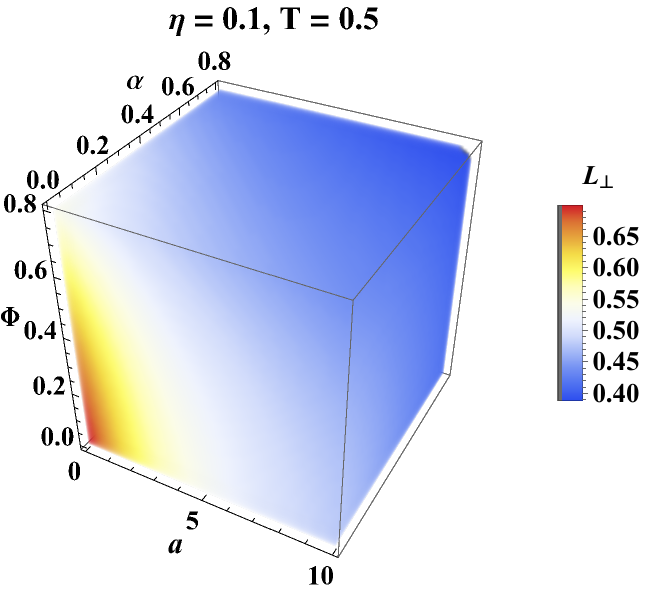}
		\caption{}
	\end{subfigure}%
	\begin{subfigure}{.33\textwidth}
		\centering
		\includegraphics[width=1\linewidth]{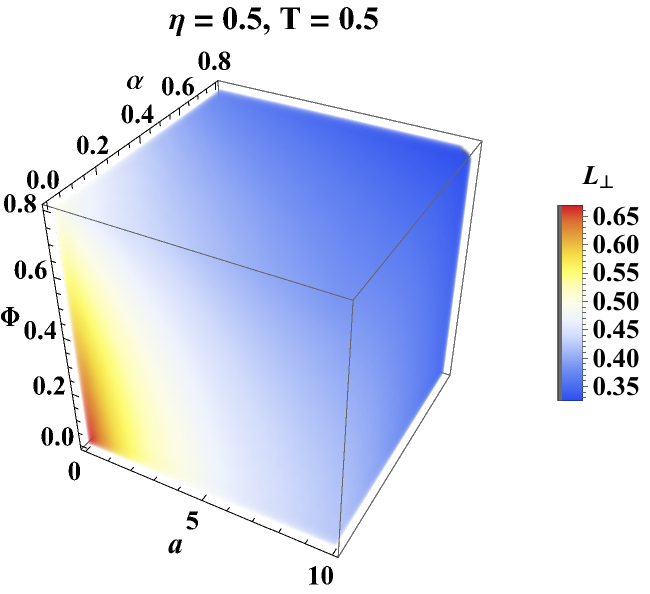}
		\caption{}
	\end{subfigure}
	\begin{subfigure}{.33\textwidth}
		\centering
       \includegraphics[width=1\linewidth]{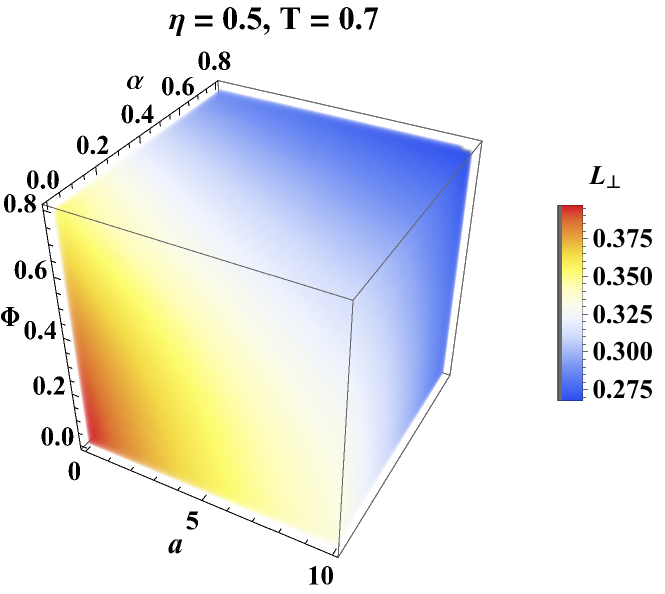}
		\caption{}
	\end{subfigure}
	\caption{Density plots illustrating the perpendicular screening length ($L_\perp$) as a function of string density, baryon potential, rapidity parameter and density of quintessence: (a) $\eta=0.1$, $T=0.5$; (b) $\eta=0.5$, $T=0.5$ and (c) $\eta=0.5$, $T=0.7$.}
\label{PerpendicularSL_Density plots}
\end{figure}

In this subsection, we focus on the configuration where the $q\bar{q}$ pair axis is aligned perpendicular to x-axis. For this purpose, we choose the static gauge by identifying $\tau=t^*$, while keeping $y=z=0$. Under these choices, the boundary conditions take the form,
\begin{equation}
u(\sigma=\pm \frac{L}{2})=0, u(\sigma=0)=u_{extrm}, u^{'}(\sigma=0)=0.
\end{equation}
Applying the boundary conditions defined above, the worldsheet action for the connecting string takes the form,
\begin{equation}\label{Perpendicular Action}
S_{NG}=-\frac{\mathcal{B}}{\kappa}\int d\sigma \sqrt{\left[ f^{2}(1+(h-1)cosh^2(\eta))+\frac{f^2}{h}(1+(h-1)cosh^2(\eta))u^{'2}
\right]}. 
\end{equation}
The Lagrangian associated with the above action is independent of the worldsheet coordinate $\sigma$, a conserved Hamiltonian-like quantity can be constructed. The corresponding constant of motion $\mathcal{W}$, is therefore given by,
\begin{equation} \label{Perpendicular Hamilton}
\frac{\partial \mathcal{L}}{\partial u'}u'-\mathcal{L}=\mathcal{W}.
\end{equation}
The simultaneous consideration of equations (\ref{Perpendicular Action}) and (\ref{Perpendicular Hamilton}) leads to a solution for $u^{'2}$ expressed as,
\begin{equation}\label{Value of u_dash_Screening}
u^{'2}=\frac{h}{\mathcal{W}}\left[ f^2+f^2(h-1)cosh^2(\eta)-\mathcal{W}^2\right]. 
\end{equation}
Since the connected string exhibits a turning point, its maximum radial penetration is determined by imposing $u' = 0$. Then, there arise two critical conditions: $h|u_{\text{extrm1}}| = 0$, corresponding to the black hole horizon, where the string dissociates into free quarks leaving with no binding energy. The other condition, $(f^2 + f^2(h-1)\cosh^2(\eta) - \mathcal{W}^2)|u_{\text{extrm2}}| = 0.$
Given $h-1 \leq 0$, Descartes' Sign Rule ensures a single real positive solution, $u_c$, for the latter condition, thereby limiting the string's radial extension to the range $0 \leq u \leq u_c$. Adopting the methodology developed in \cite{chakrabortty2016back, Pokhrel:2024wht, Pokhrel:2025kxy}, the separation between the quark and anti-quark $L$ is evaluated by integrating equation (\ref{Value of u_dash_Screening}) while imposing the boundary condition $u(\sigma = \pm \frac{L}{2}) = 0$.  The perpendicular distance, $L_\perp$, is then expressed as,
\begin{equation}\label{LS_Perp_Equation}
L_\perp=\int^{u_c}_{0} \frac{2\mathcal{W} du}{\sqrt{h}\left[ f^2(1+(h-1)cosh^2(\eta)-\mathcal{W}^2)\right]^{\frac{1}{2}}}.
\end{equation}
Using equation (\ref{LS_Perp_Equation}), the separation length is evaluated and the maximum separation distance which is identified as the screening length of the $q\bar{q}$ pair. For specific parameter values corresponding to the screening length, a density plot is presented in figure (\ref{PerpendicularSL_Density plots}) to depict how the screening length varies across the entire parameter space. \\
From figure (\ref{PerpendicularSL_Density plots}), it is seen that the screening length decreases with increasing rapidity parameter, string density, baryon potential, density of quintessence and temperature.

Furthermore, we investigate the potential energy for different values of the separation distance $L_\perp$ of the $q\bar{q}$ pair. Holographically, using the relation \cite{liu2007anti} below, the binding energy between the $q\bar{q}$ pair can be computed as,
\begin{equation}\label{Potential energy}
V=-\frac{S_{NG}-S_0}{\mathcal{B}},
\end{equation}
here, $S_0$ denotes the action of two independent strings stretching from the AdS boundary to the black hole horizon, which accounts for self energies of the disconnected configuration of an isolated $q\bar{q}$ pair. In the boundary theory, these strings correspond to two free quarks. The action $S_0$ can be calculated from the expression,
\begin{equation}
S_0=-\frac{2 \mathcal{B}}{\kappa} \int_{0}^{u_h} \sqrt{-det (G_{\mu\nu}\partial_{\alpha} X^\mu \partial_\beta X^\nu)},
\end{equation}
To incorporate the effects from the both quarks and anti-quark, we multiply by the factor of $2$ for action of single quark. Using the expression of $L_\perp(\mathcal{W})$, we study the potential energy of $q\bar{q}$ and solve for $\mathcal{W}(L_\perp)$. Furthermore, we investigate the potential energy of the $q\bar{q}$ pair as a function of $L$ using $\mathcal{W}$($L_\perp)$ in equation (\ref{Potential energy}) through (\ref{Value of u_dash_Screening}) and (\ref{Perpendicular Action}). 
\begin{figure}[h!]
	\begin{subfigure}{.4\textwidth}
		\centering
		\includegraphics[width=1\linewidth]{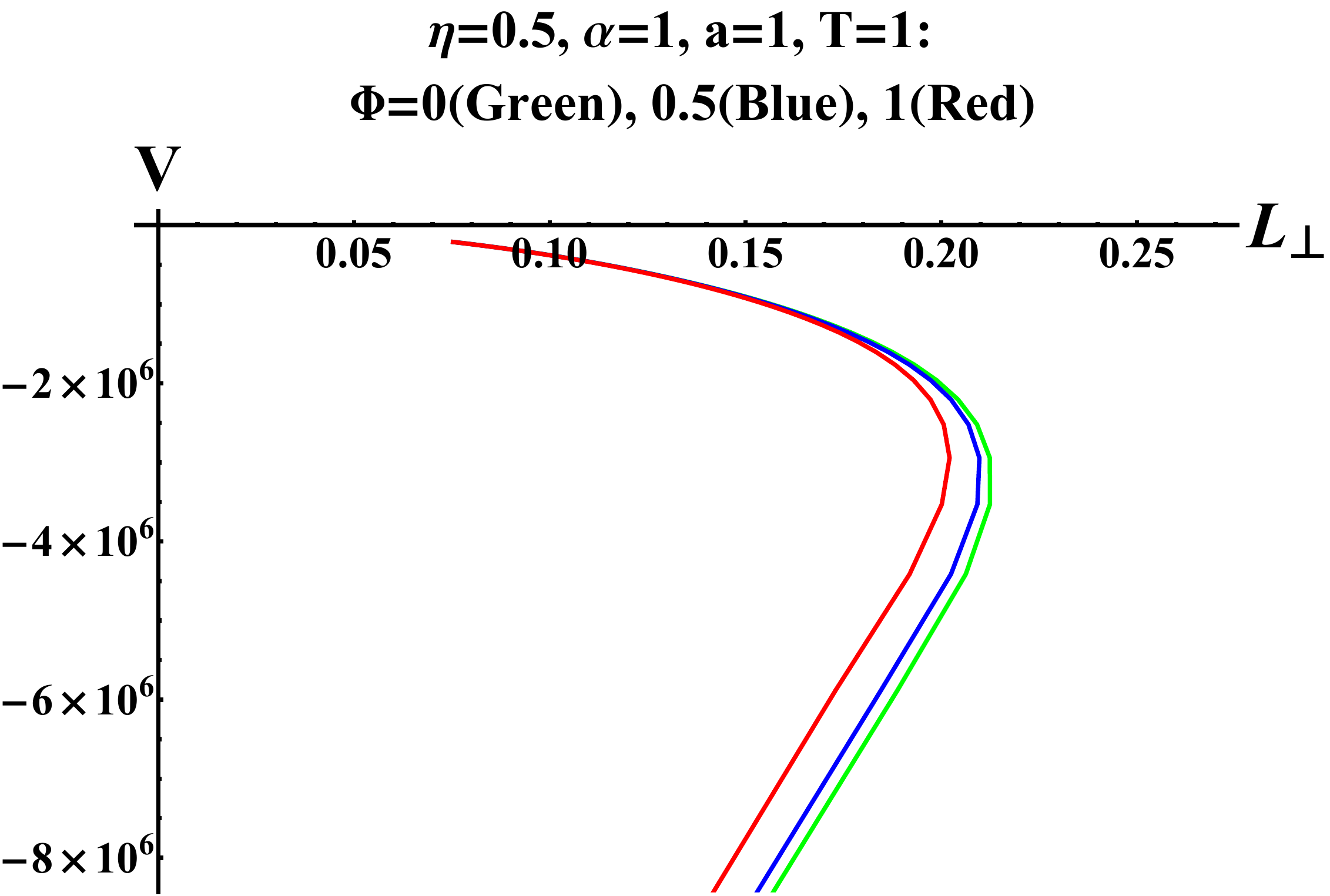}
		\caption{}
	\end{subfigure}%
	\begin{subfigure}{.4\textwidth}
		\centering
		\includegraphics[width=1\linewidth]{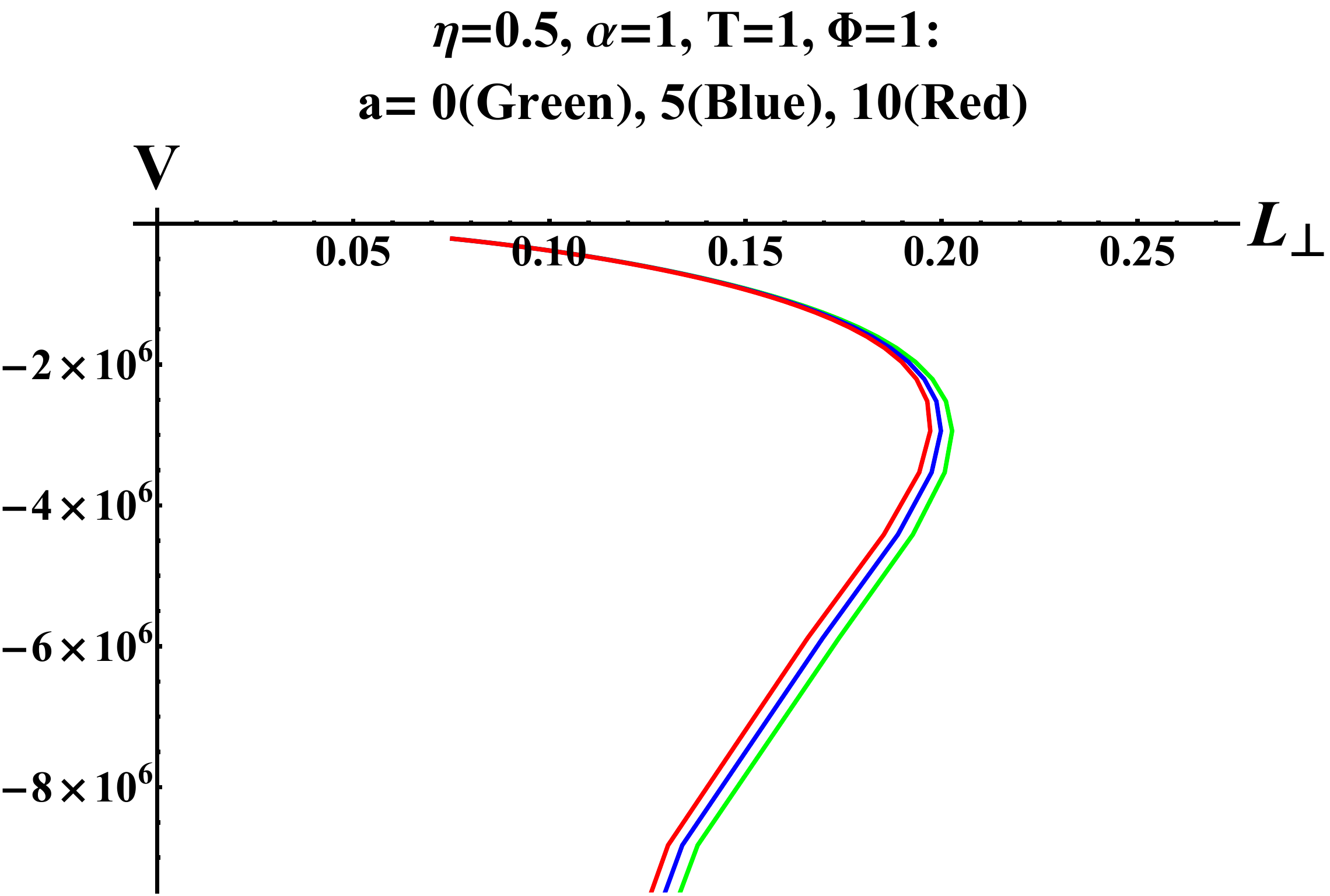}
		\caption{}
	\end{subfigure}
	\begin{subfigure}{.4\textwidth}
		\centering
		\includegraphics[width=1\linewidth]{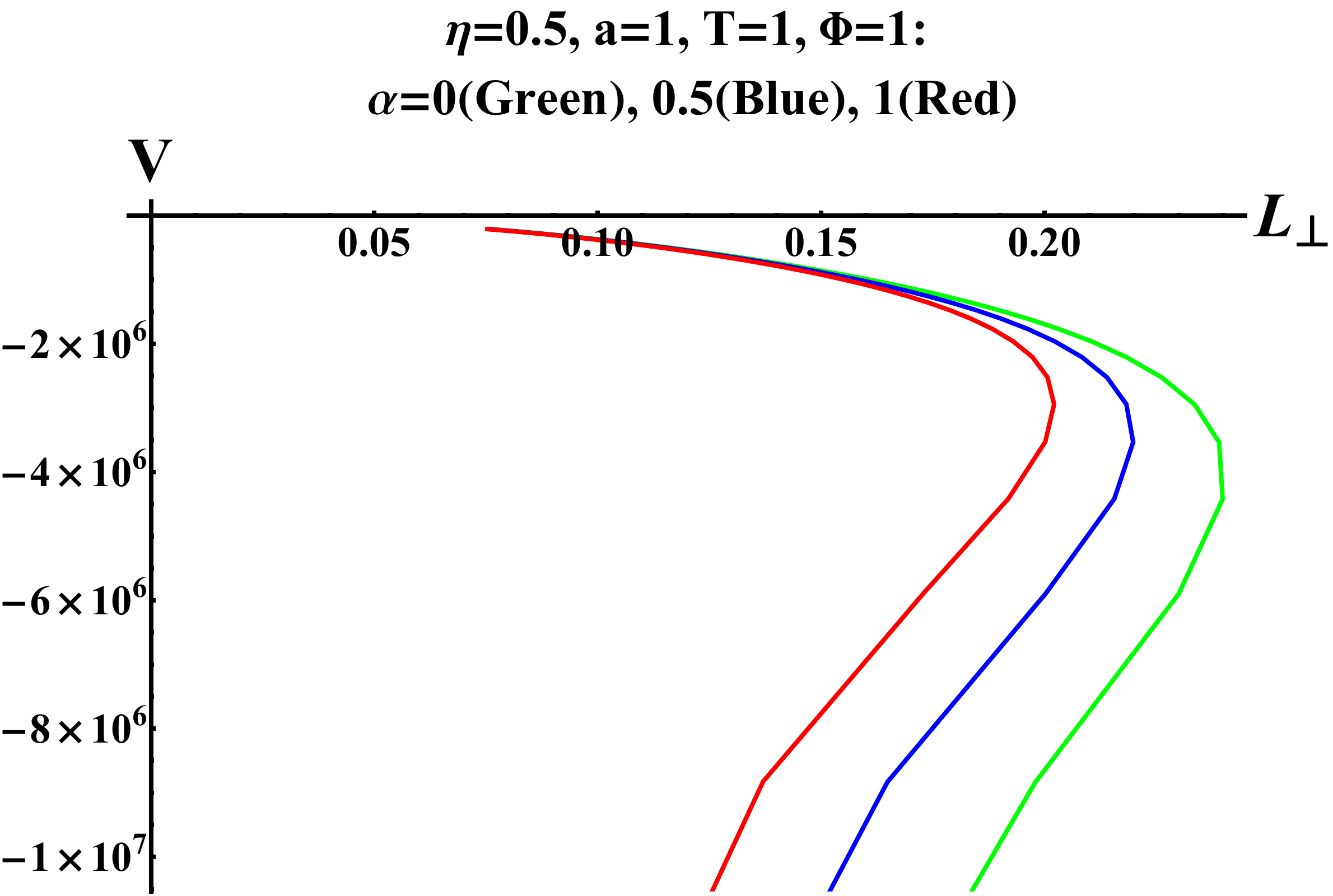}
		\caption{}
	\end{subfigure}
	\begin{subfigure}{.4\textwidth}
		\centering
		\includegraphics[width=1\linewidth]{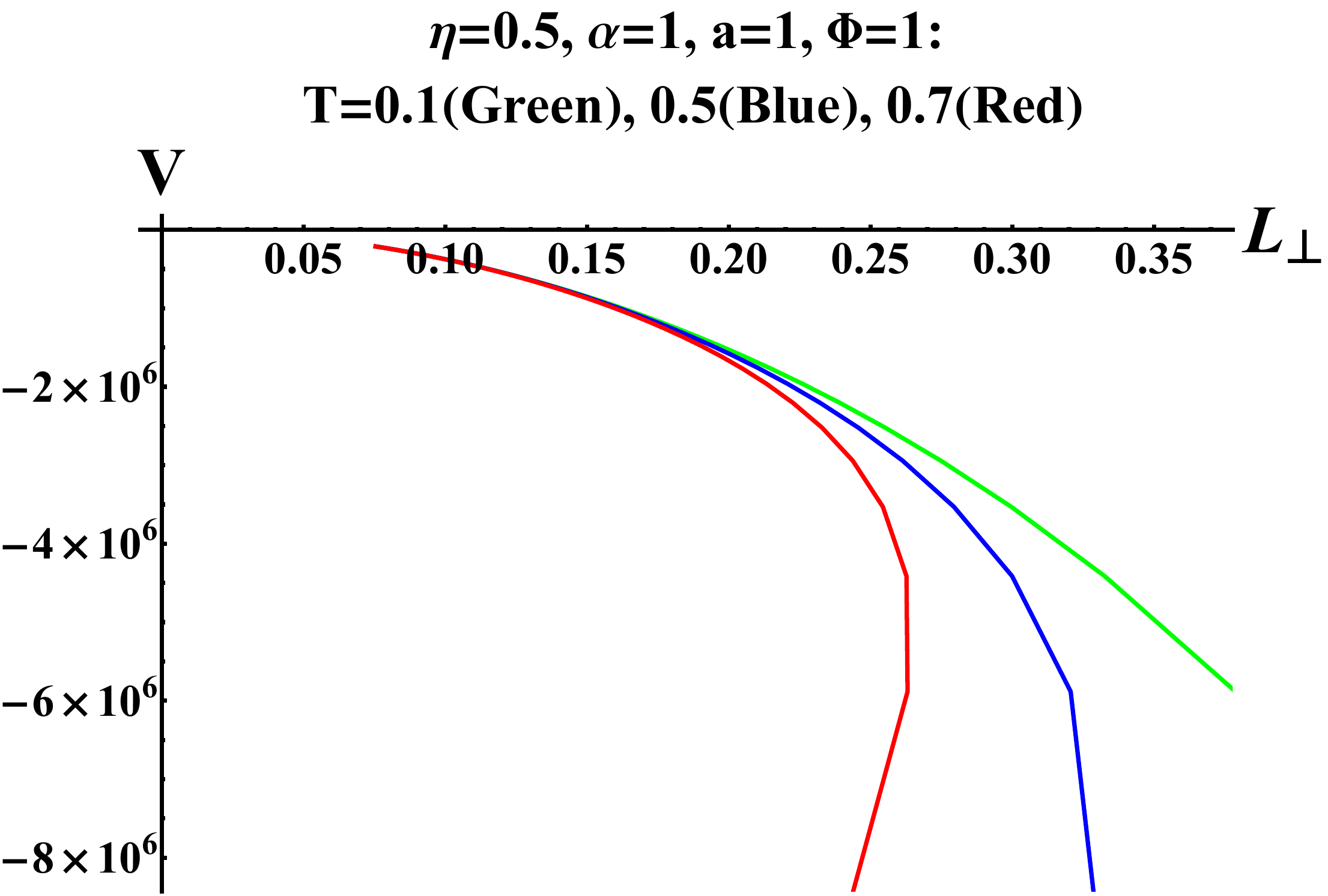}
		\caption{}
	\end{subfigure}
	\centering
	\begin{subfigure}{.4\textwidth}
		\centering
		\includegraphics[width=1\linewidth]{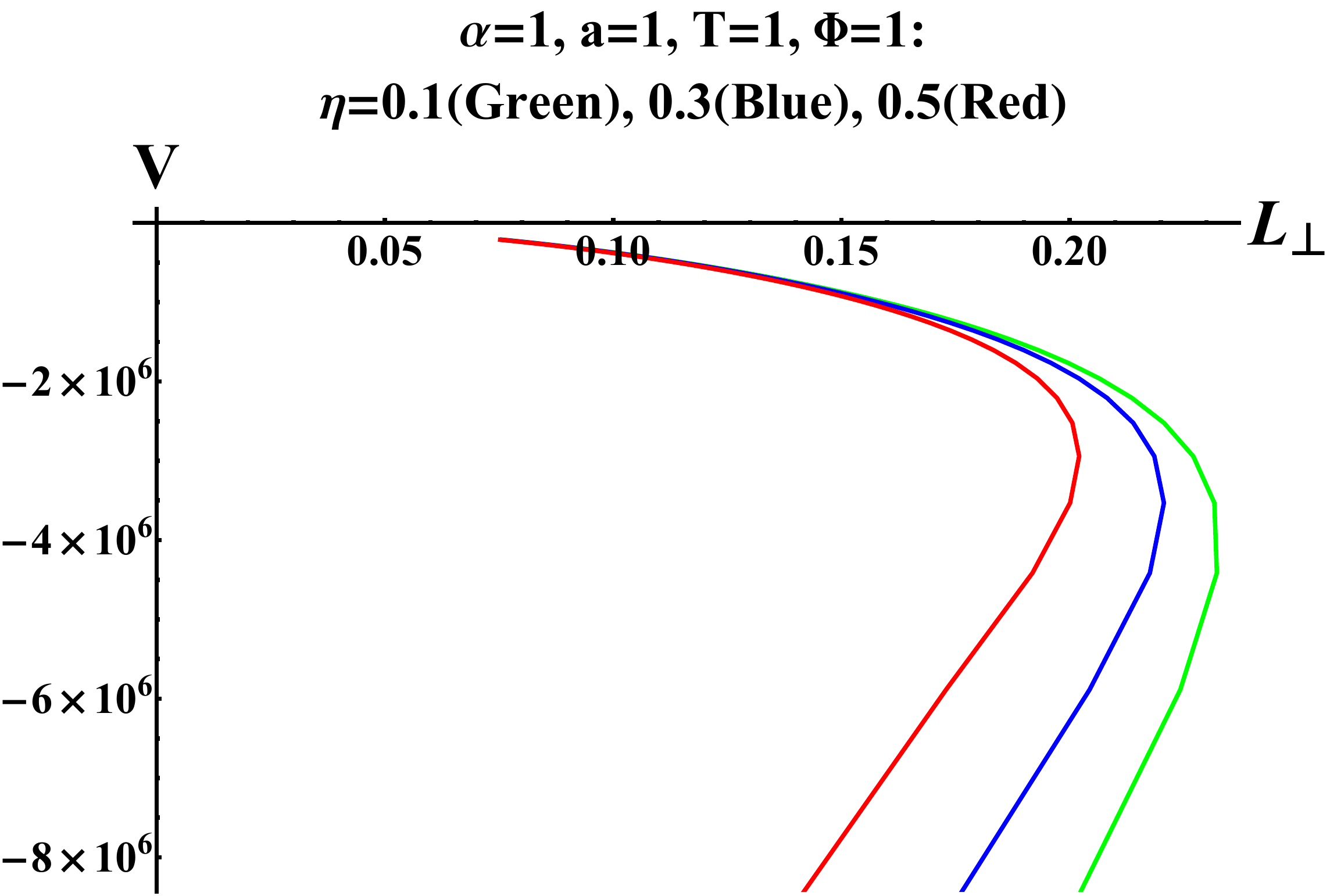}
	\end{subfigure}
\caption{Binding energy $V(L_\perp$) of the quark-antiquark pair.}
\label{L Perpendicular Binding Energy}
\end{figure}
In figure (\ref{L Perpendicular Binding Energy}), the binding energy V of the $q\bar{q}$ and the perpendicular screening length $L_\perp$ have been plotted keeping the four parameters constant and varying the last parameter for three different values. Furthermore, as illustrated in (\ref{L Perpendicular Binding Energy}), two distinct branches of the binding energy emerge for a given set of parameters when $L_\perp < L_s$. The larger value of $\mathcal{W}$, the stronger the binding between the quark and anti-quark. The configuration with the lower (more negative) binding potential $V$ is energetically favored. As the potential energy increases with any of the relevant parameters, the binding between the quark-antiquark weakens, thereby destabilizing the confined state. Once the potential reaches a critical value, the bound state dissociates, indicating the transition of the $q\bar{q}$ pair to the deconfined QGP phase.

\subsection{Parallel Orientation }\label{Parallel Case}
\begin{figure}[h!]
	\begin{subfigure}{.33\textwidth}
		\centering
		\includegraphics[width=1\linewidth]{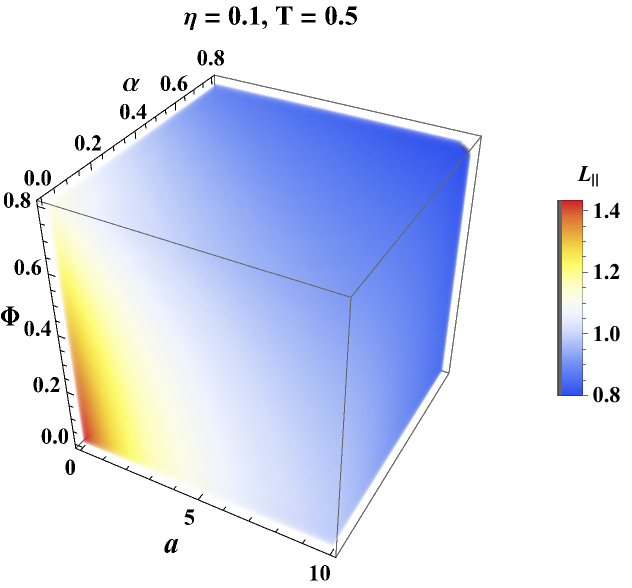}
		\caption{}
	\end{subfigure}%
	\begin{subfigure}{.33\textwidth}
		\centering
		\includegraphics[width=1\linewidth]{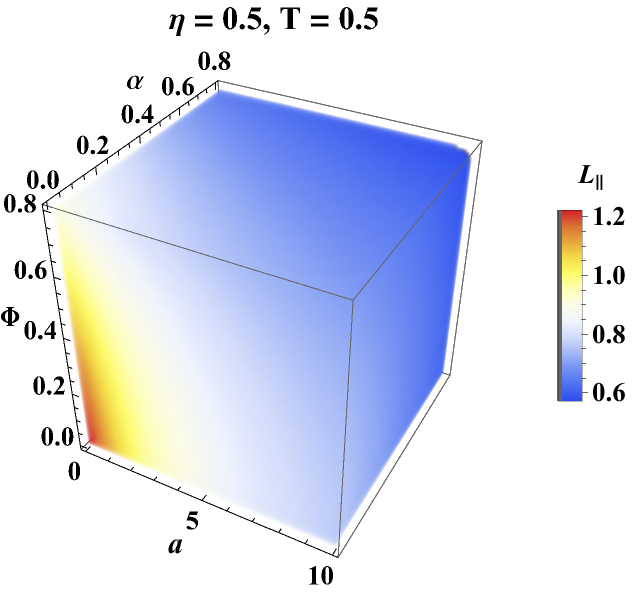}
		\caption{}
	\end{subfigure}
	\begin{subfigure}{.33\textwidth}
		\centering
		\includegraphics[width=1\linewidth]{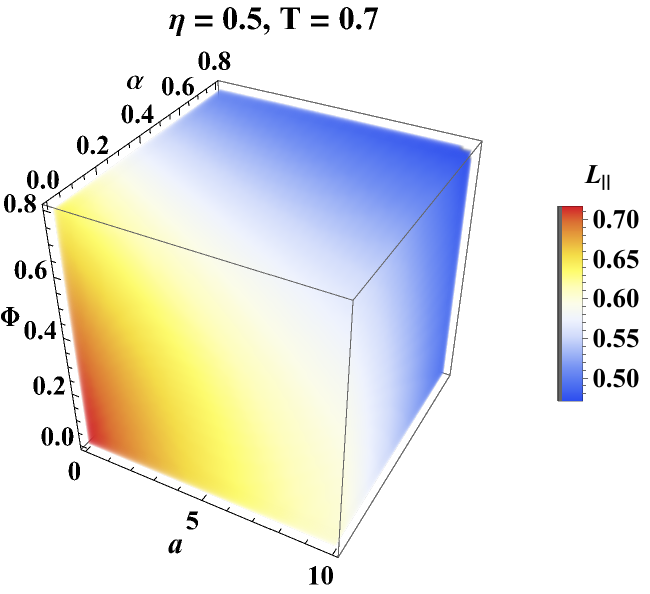}
		\caption{}
	\end{subfigure}
	\caption{Density Plots for different Temperature and rapidity parameter for parallel orientation of the $q\bar{q}$ pair.}
\label{Density Plots_Parallel}
\end{figure}

\begin{figure}[h!]
	\begin{subfigure}{.4\textwidth}
		\centering
		\includegraphics[width=1\linewidth]{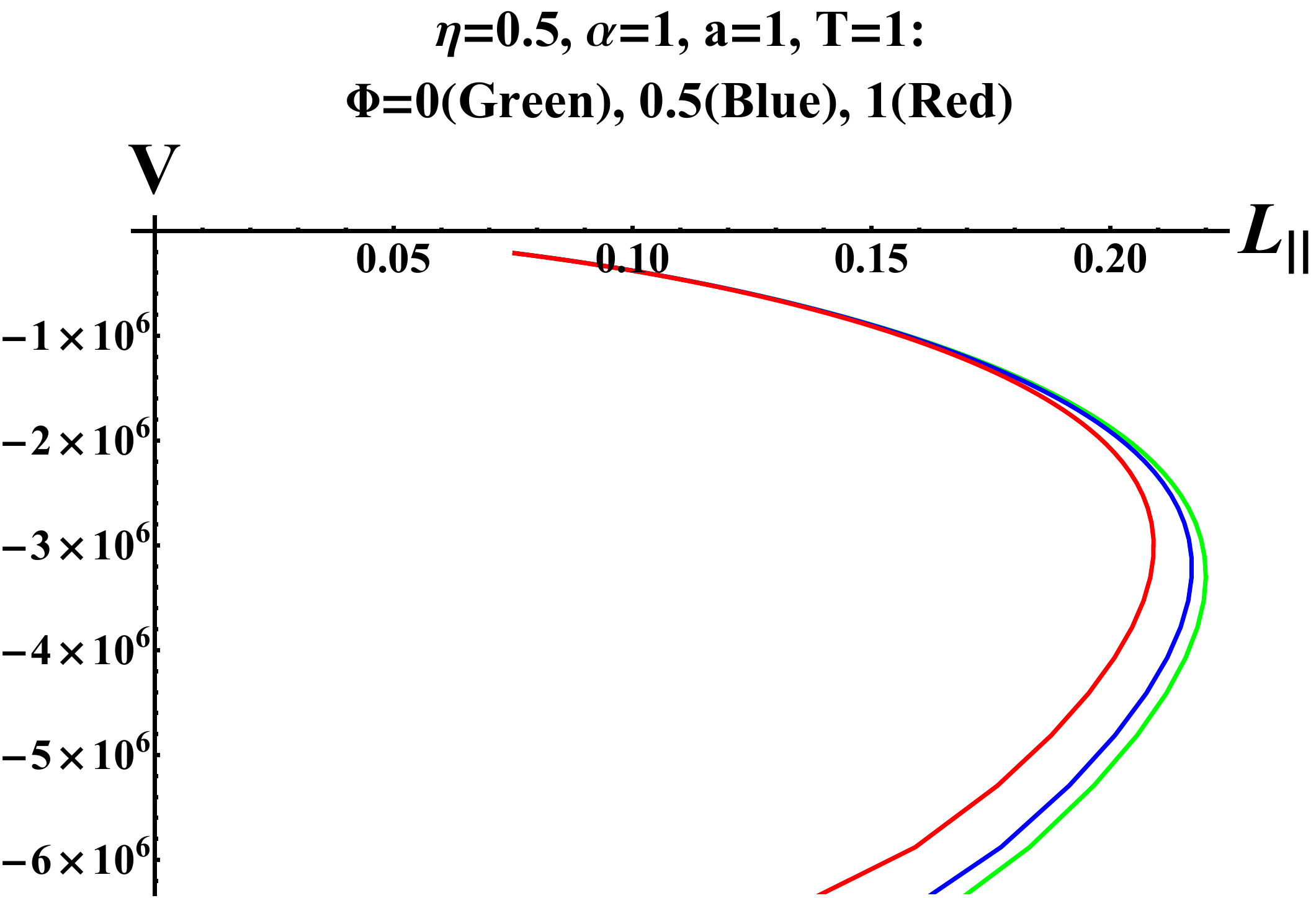}
		\caption{}
	\end{subfigure}%
	\begin{subfigure}{.4\textwidth}
		\centering
		\includegraphics[width=1\linewidth]{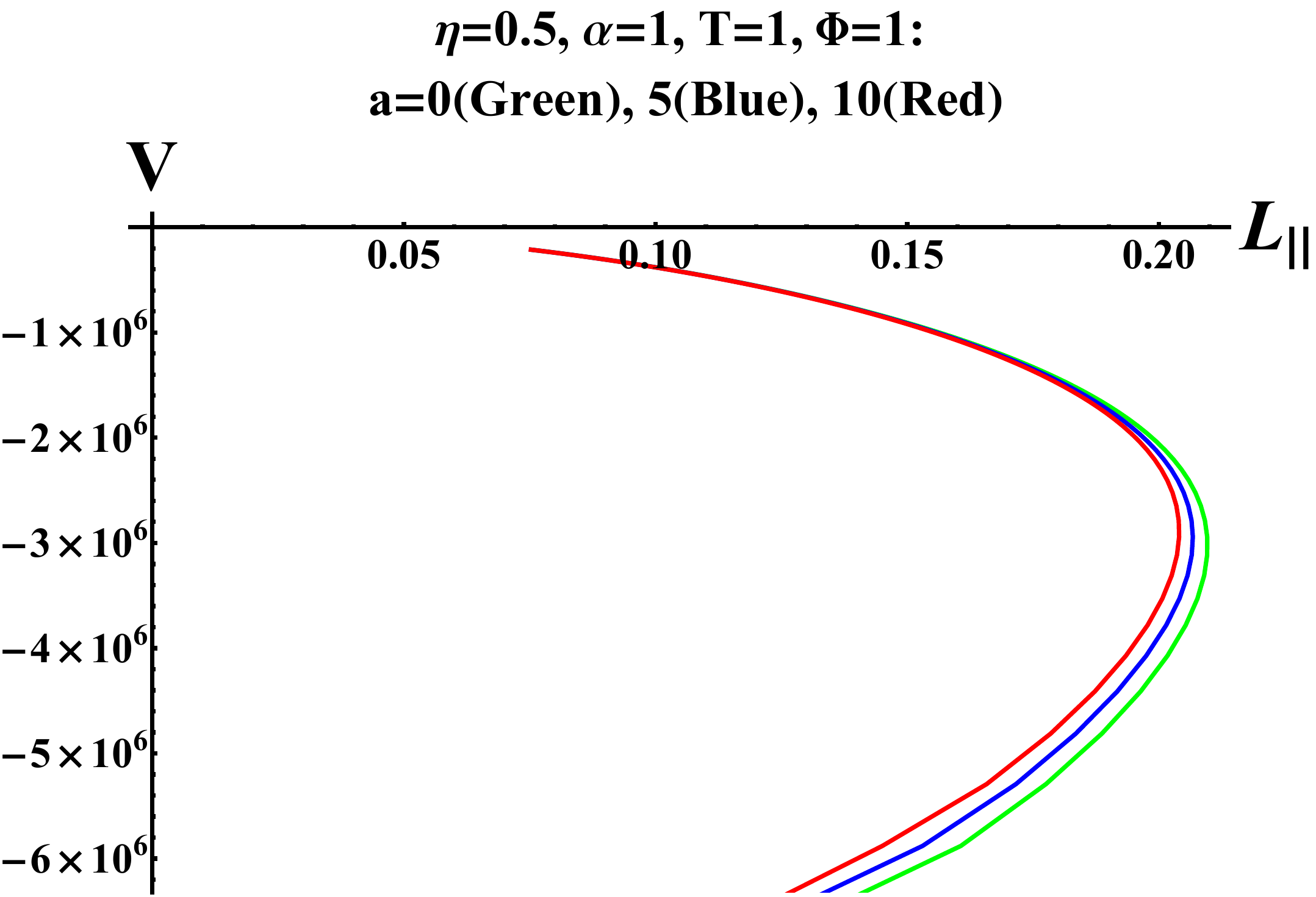}
		\caption{}
	\end{subfigure}
	\begin{subfigure}{.4\textwidth}
		\centering
		\includegraphics[width=1\linewidth]{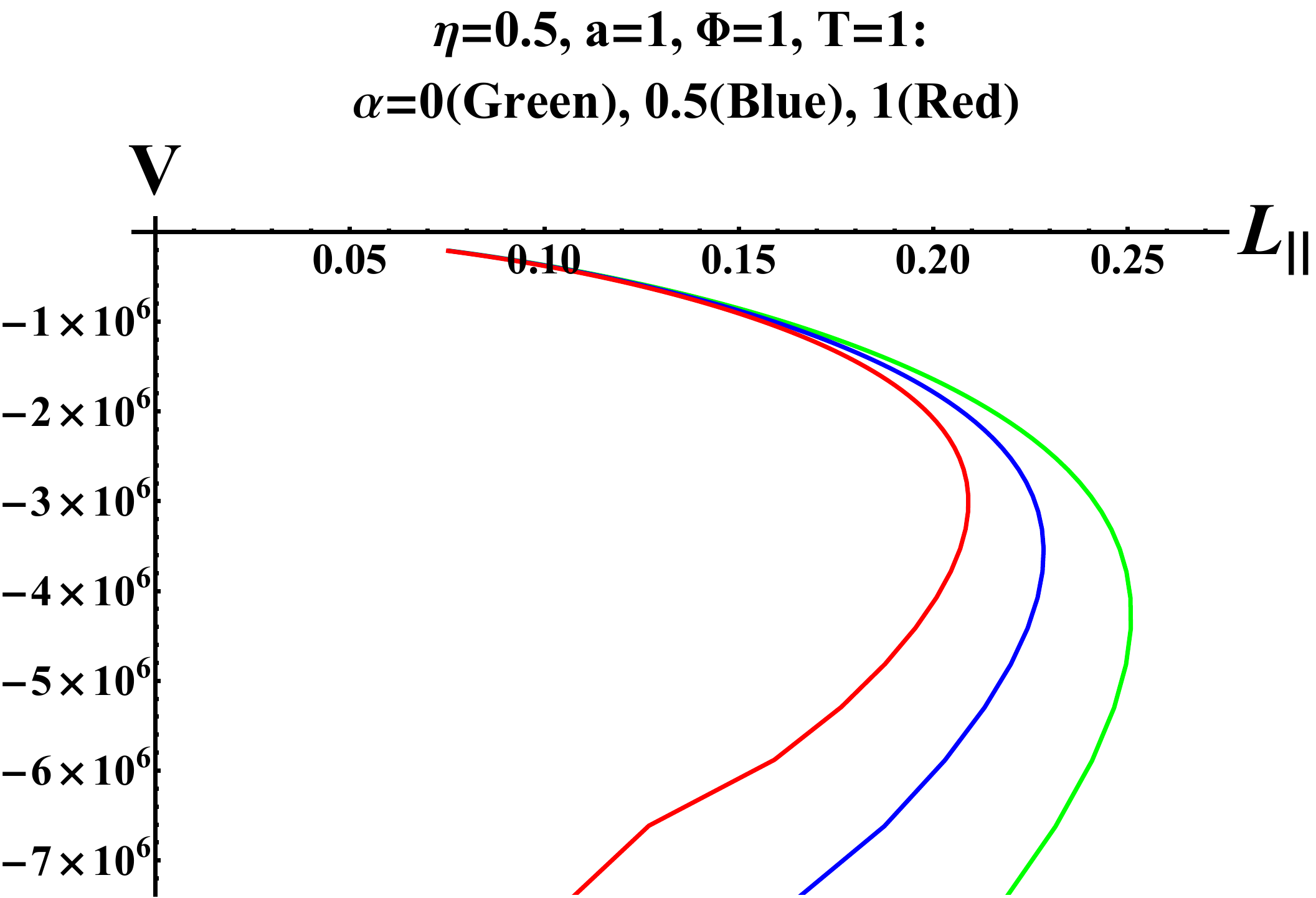}
		\caption{}
	\end{subfigure}
	\begin{subfigure}{.4\textwidth}
		\centering
		\includegraphics[width=1\linewidth]{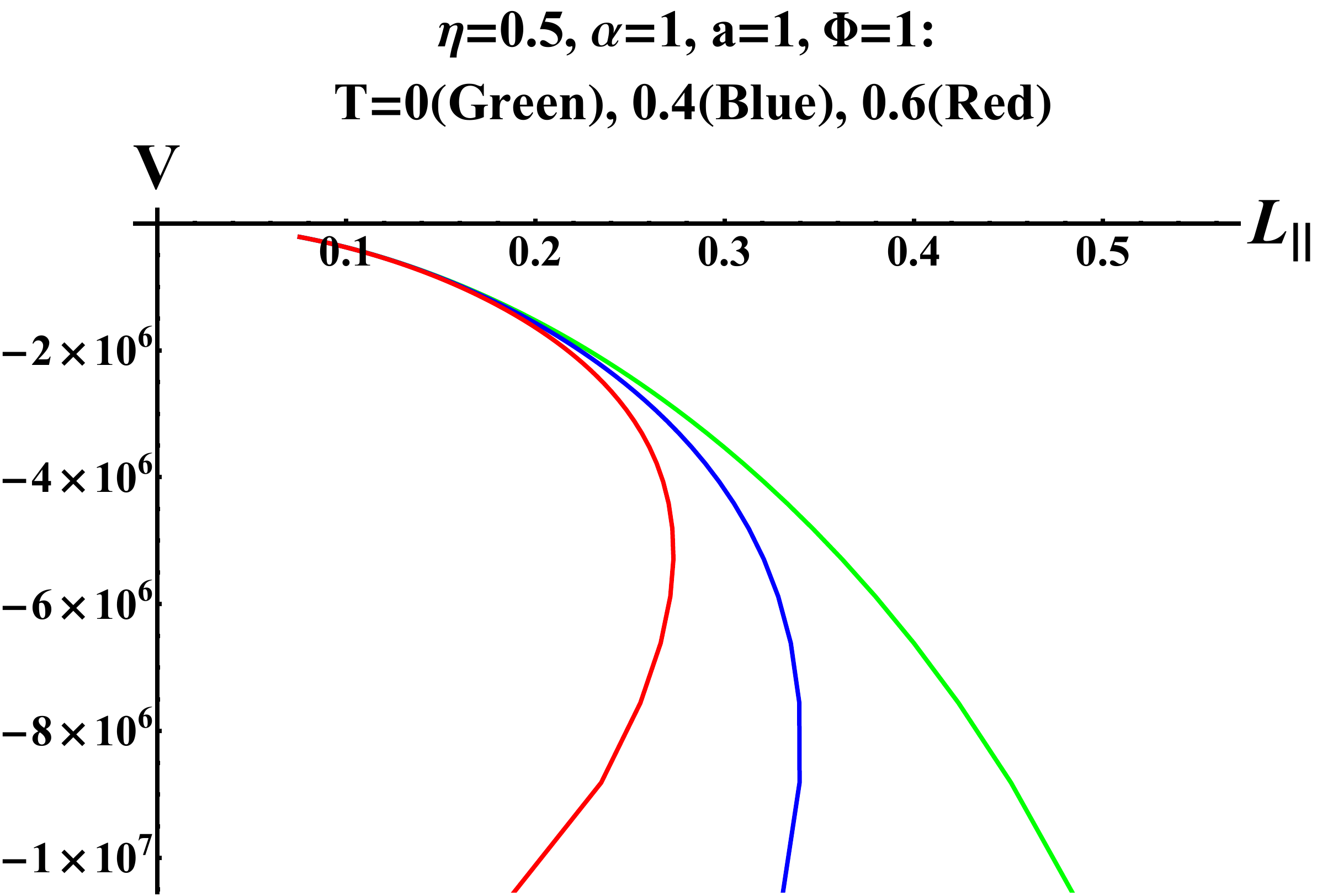}
		\caption{}
	\end{subfigure}
	\centering
	\begin{subfigure}{.4\textwidth}
		\centering
		\includegraphics[width=1\linewidth]{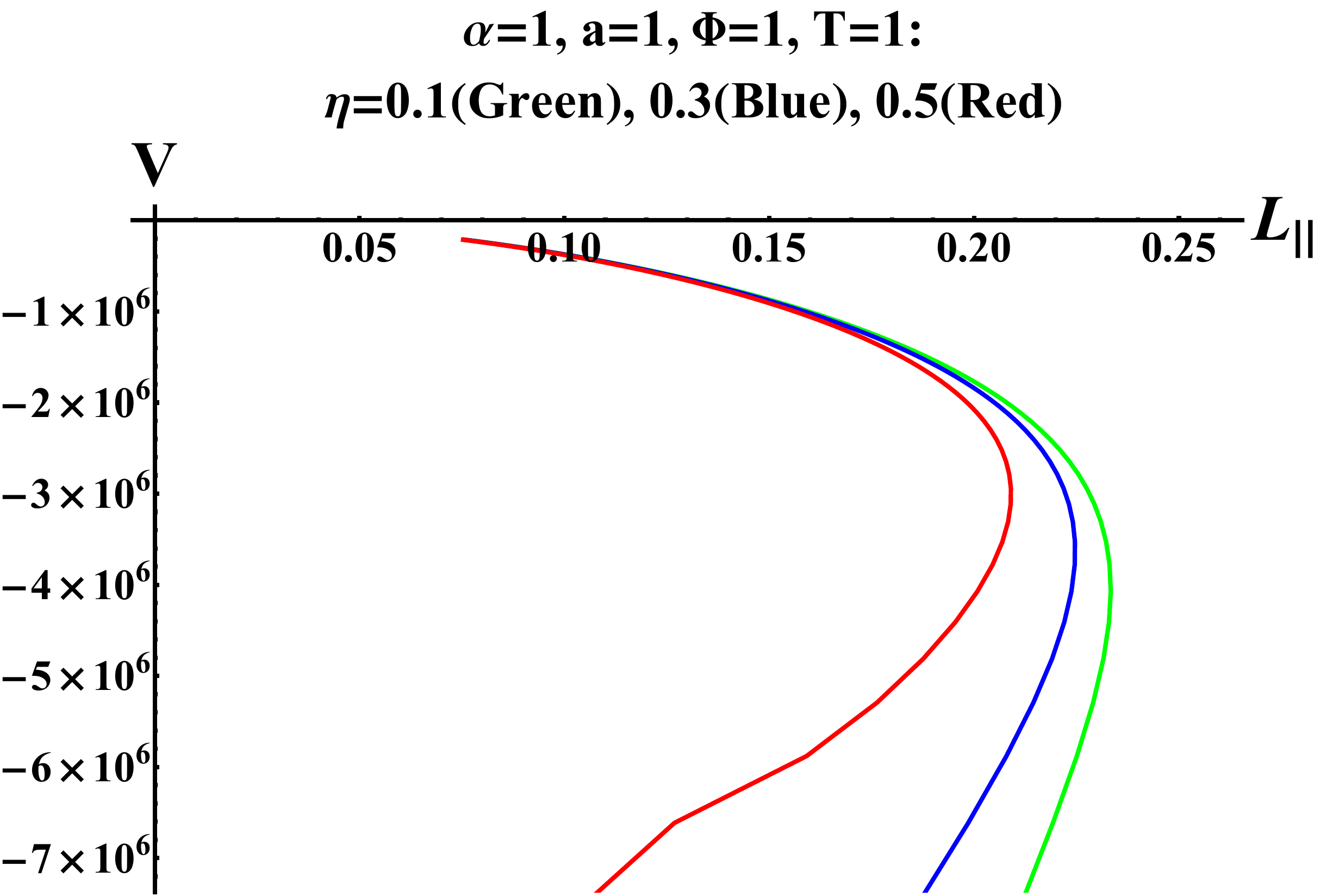}
	\end{subfigure}
	\caption{Binding energy $V(L_\parallel$) of the quark-antiquark pair.}
	\label{Figure_L vs_V_Parallel }
\end{figure}

\begin{figure}[h!]
\begin{subfigure}{.5\textwidth}
\centering
\includegraphics[width=1\linewidth]{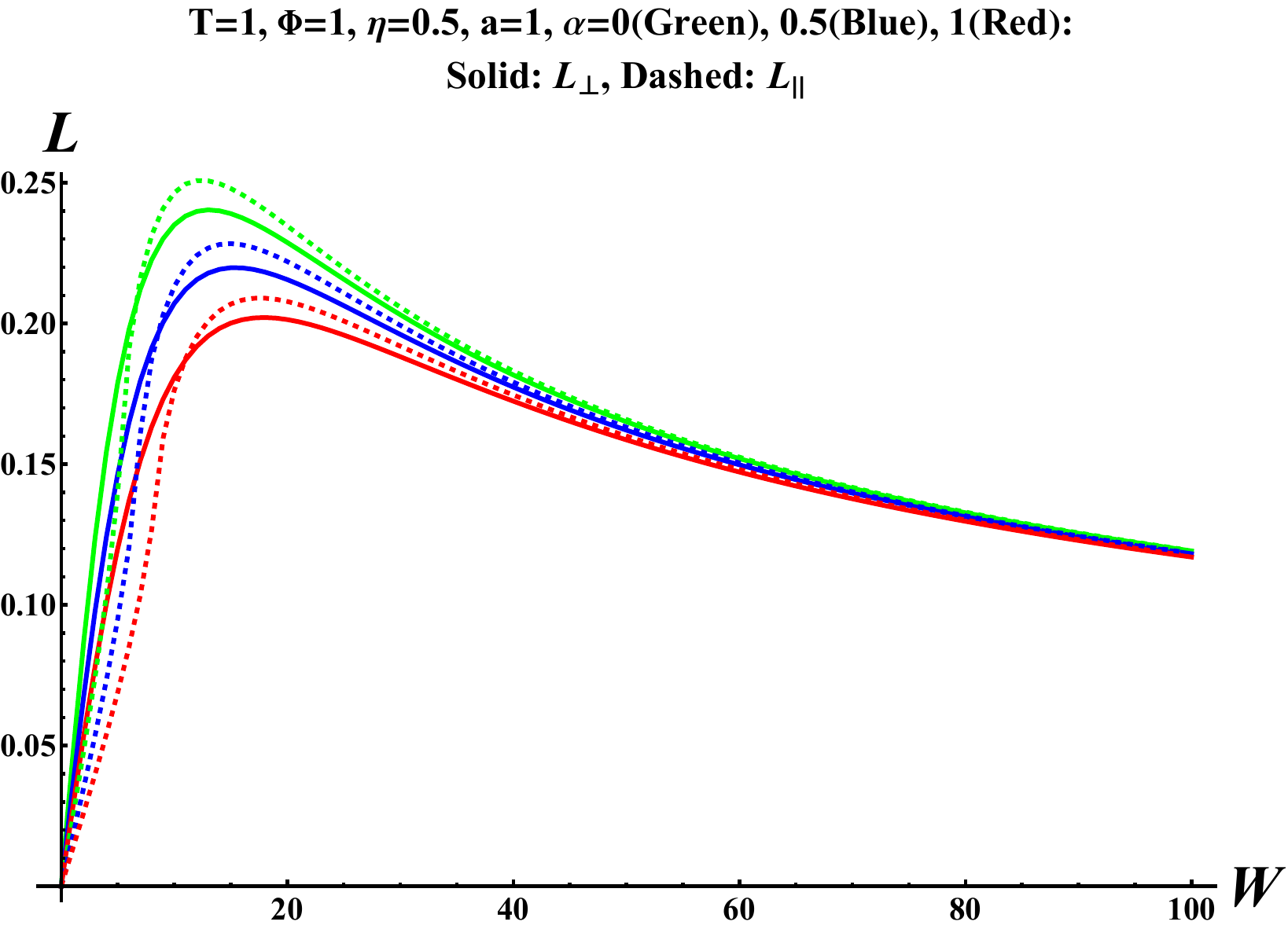}
\caption{}
\end{subfigure}%
\begin{subfigure}{.5\textwidth}
\centering
\includegraphics[width=1\linewidth]{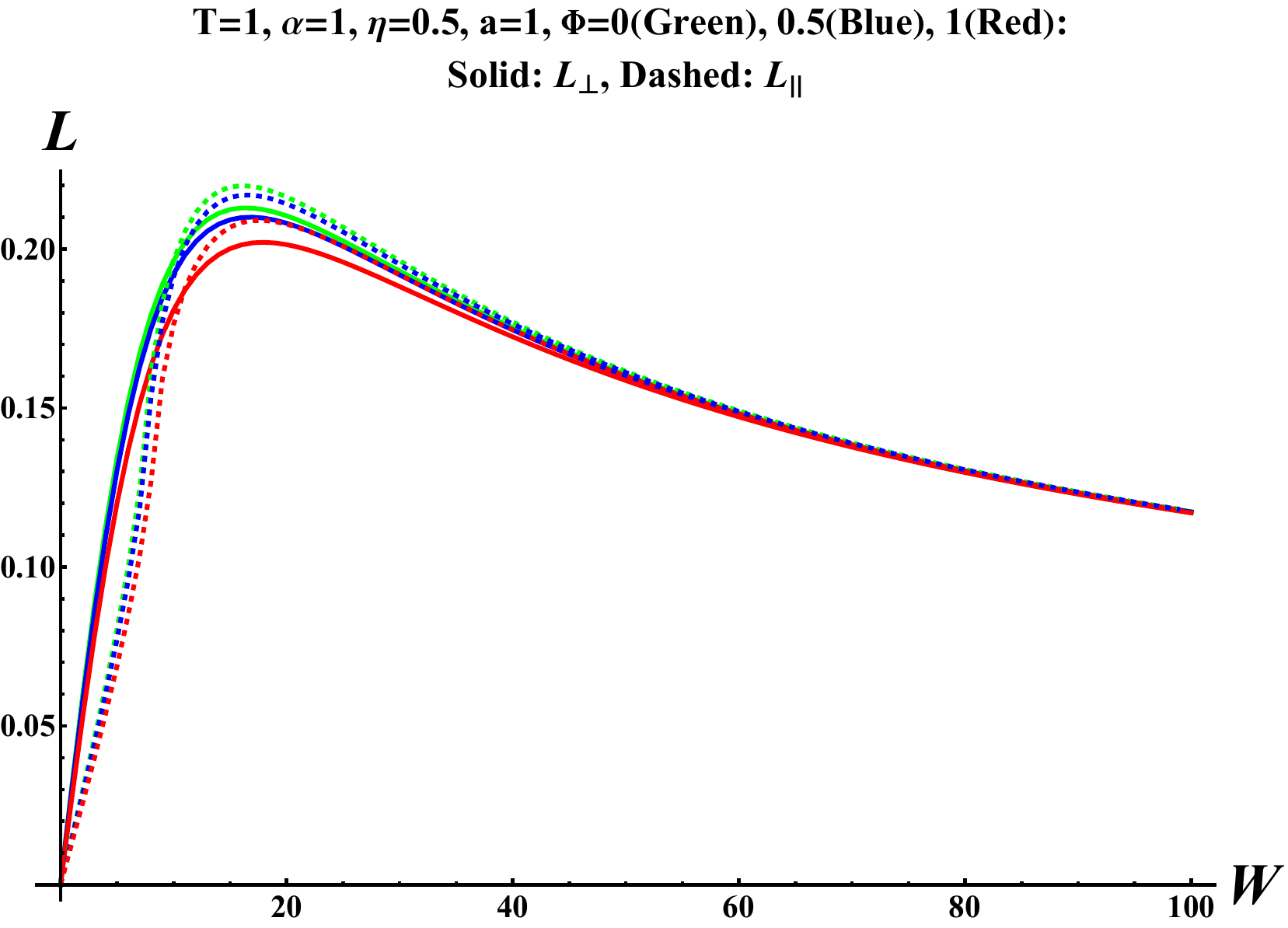}
\caption{}
\end{subfigure}%
\caption{Screening Length ($L$) vs constant of motion $\mathcal{W}$. Solid line denotes perpendicular configuration while dashed line represents parallel orientation.}
\label{Figure_Comparison}
\end{figure}

In this subsection, we consider the configuration in which the $q\bar{q}$ pair is directed along the z-axis. Accordingly, the static gauge is chosen as,
\begin{equation}
\tau=t^*, \sigma=z, x=y=0.
\end{equation} \noindent
With the above choice of static gauge, the boundary conditions takes the form
\begin{equation}
u(\sigma=\pm \frac{L}{2})=0, u(\sigma=0)=u_{extrm}, u^{'}(\sigma=0)=0.
\end{equation}\noindent
By applying the boundary conditions, we can determine the corresponding world-sheet action as,
\begin{equation}
 S_{NG}=-\frac{\mathcal{B}}{\kappa} \int d\sigma f\left[{h+\left(\frac{1}{h}+(1-\frac{1}{h})cosh^2(\eta)\right)u^{'2}}\right]^{\frac{1}{2}}. \label{Action for ||}
\end{equation}
In equation (\ref{Action for ||}), the Lagrangian does not exhibit an explicit dependence on $\sigma$. Hence, similar to perpendicular case we can construct the Hamilton's like equation and obtain the value of $u^{'2}$ as, 
\begin{equation}
u^{'2}=\frac{h^2}{\mathcal{W}^2}\left[\frac{(f^2h-\mathcal{W}^2)}{1+(h-1)cosh^2(\eta)}\right].
\end{equation}
The solution of the above equation is given as,
\begin{equation}
f^2h-\mathcal{W}^2|_{u_{extrm2}}=0.
\end{equation}
The above equation determines the radial turning point $u_c$ of the connected string. Consequently, the inter quark separation is expressed as,
\begin{equation}
L_{\parallel}=\int^{u_c}_{0} \frac{2\mathcal{W}}{h} \frac{\sqrt{1+(h-1)cosh^2(\eta)}}{\sqrt{f^2h-\mathcal{W}^2}}.
\end{equation}
Following our earlier approach, we proceed to examine the nature of $L_{\parallel}$ through graphical representation. From the figure (\ref{Density Plots_Parallel}), it can be concluded that, as the rapidity parameter, temperature, string density, potential and density of quintessence increase, the screening length correspondingly decreases. 
\\ Following the procedure of previous subsection, we analyze the potential $q\bar{q}$ pair as a function of the relevant parameters. In figure (\ref{Figure_L vs_V_Parallel }), we plot $L_\parallel$ vs potential energy V keeping the four parameters constant and varying the fifth one with three different values. The nature of the plots remains the same as in figure (\ref{L Perpendicular Binding Energy}).\\
Conclusively, the figure (\ref{Figure_Comparison}) illustrates the comparison between the screening length of the perpendicular configuration (solid line) and parallel orientation (dashed line) for different value of quintessential density ($\alpha$) and baryon potential ($\Phi$). In the figure (\ref{Figure_Comparison}), the parameter $\alpha$ governs the strength or contribution of quintessence dark energy and $\Phi$ as the baryon potential, varying $\alpha$ and $\phi$ $=0$ (Green), $0.5$ (Blue) and $1$ (Red) illustrates a sequence of increasing dominance of quintessence and baryon potential in shaping the background spacetime, respectively. When the value of $\alpha$ and $\Phi$ increases from $0$ to $1$, the maximum separation distance $L$ decreases in both the scenarios. This demonstrates that the quintessence and potential suppress the screening length meaning the $q\bar{q}$ pairs are screened at the shorter distance in the presence of stronger quintessential fields and potential. For dominance of quintessence, this outcome is anticipated since the quintessence exerts an outward pressure, a repulsive force (negative pressure). This outward push naturally makes it difficult for $q\bar{q}$ pairs to stay bound together, resulting to faster destabilization. The general conclusion can be drawn for both figures that the screening length corresponding to the parallel orientation is larger than that for the perpendicular orientation, resulting in a more stable $q\bar{q}$ bound state.  
\section{Summary and Discussion}\label{conclusion}
In this work, within the framework of the AdS/CFT conjecture, we investigated the drag force acting on the heavy quark, jet quenching parameter, the screening length, and binding energy of the $q\bar{q}$ pairs in the strongly coupled baryon rich thermal plasma with flavor quark dual to the charged black hole in presence of string cloud and surrounded by quintessence. The flavor quarks are represented by the strings' end points, while the gauge theory's baryon potential is represented by the potential at the boundary caused by the black hole's charge. We have computed the heavy quark's drag force acting on an external heavy probe quark moving in the thermal plasma. The heavy quark drag force experienced by the external probe quark is governed by the temperature, heavy quark velocity, baryon potential, quintessential density and the density of uniformly distributed string cloud. The density plots reveal that increasing any of these parameters results in an enhancement of the heavy quark drag force, indicating stronger energy dissipation experienced by the propagating probe quark. Furthermore, the drag force is significant at higher velocity and temperature due to medium iteration with the influence of quintessence.

The jet quenching parameter, linked to energy dissipation and suppression of high transverse momentum heavy quark $q\bar{q}$ pairs. It was found that jet quenching increases with temperature, baryon potential, string cloud density and quintessence's density indicating a greater heavy quark suppression. We also observed that increasing  the value of density of quintessence ($\alpha$), the $\hat{q}$ also increases implying a stronger interaction between the fast moving partons and the medium (QGP). This suggests that a higher density of quintessence (as incorporated through the normalization constant) may enhance the QGP as more effective medium for scattering and slowing down these energetic partons. Moreover, at higher temperature in presence of quintessence, the medium effect is significant leading to a stronger suppression of high transverse momentum of $q\bar{q}$ pairs thereby increasing jet quenching parameter.

Similarly, for screening length, $q\bar{q}$ pair whose dynamics are represented by a Wilson loop, emerges as an open string stretching across the bulk of the AdS spacetime, with its end points are fixed on the boundary. By analyzing the Wilson loop, one can extract the dependency of the quark–antiquark potential on their separation length $L$, which in turn, determines the maximum screening length of the pair in thermal plasma. In this literature, we investigated the screening length of a $q\bar{q}$ pair moving in a strongly coupled $\mathcal{N}=4$ SYM thermal plasma. The key focus of this study was to investigate the influence of quintessence on the configuration of the $q\bar{q}$ pair, specifically, when the $q\bar{q}$ pair is aligned either parallel or perpendicular to the direction of motion and the corresponding binding potential is evaluated. In both configuration, the screening length decreases with increasing the temperature, baryon potential, density of quintessence and rapidity parameter. However, the decreasing rate is slower in parallel configuration than the perpendicular. This indicates that perpendicular configuration of $q\bar{q}$ pair is more likely to dissociate under the thermal agitation of plasma, dense baryonic conditions and increasing the density of quintessence. This work also studied the binding energy for both the configuration and found that the binding energy becomes more negative with increasing the values of the parameters the perpendicular orientation of the $q\bar{q}$ pair.  This also suggests, the perpendicular orientation is less stable compared to the parallel orientations.

Overall, the results obtained for the drag force, jet quenching parameter and screening length are consistent with the previous studies. The consistency of our results with previous investigations provides additional support for the holographic approach as a useful tool for studying the properties of strongly coupled medium. Therefore, our findings complement existing results in the literature and contribute to a better understanding of drag force, jet quenching and screening phenomena in strongly coupled plasma. Future work may focus on examining relaxation time, thermalization and other properties of same system.

\section{Acknowledgement}
Indra K.P. Chettri acknowledges the financial support provided by Sikkim Manipal University through the Dr. TMA-Pai Research Grant and Karma Pincho Sherpa for suggesting the ideas to improve this manuscript.
 
\printbibliography

\end{document}